\documentclass[10pt]{article}

\usepackage{moreverb}

\usepackage{geometry}
\usepackage[table]{xcolor}

\usepackage[colorlinks,bookmarksopen,bookmarksnumbered,citecolor=red,urlcolor=red]{hyperref}
\usepackage{breakurl}
\usepackage{ragged2e}

\usepackage[T1]{fontenc}        

\usepackage[utf8x]{inputenc}    

\usepackage{pifont}

\usepackage{pdflscape}

\usepackage{float}
\usepackage{multirow}
\usepackage{makecell}
\usepackage{array}
\usepackage{subfig}
\usepackage{caption}
\usepackage[export]{adjustbox}
\usepackage{afterpage}
\usepackage{booktabs}

\usepackage{mathptmx}
\usepackage{soul}\setuldepth{article}
\usepackage{ucs}                
\usepackage{amsmath}            
\usepackage{amsfonts}
\usepackage{amssymb}
\usepackage{amsthm} 
\usepackage{mathtools}
\usepackage{bbm}

\usepackage{thmtools}
\usepackage{dsfont}
\usepackage{color}
\usepackage{graphicx} 
\usepackage{epstopdf}
\usepackage{textcomp}            
\usepackage{palatino}            
\usepackage{eulervm}            
\usepackage{dsfont}

\usepackage{varioref}            
\usepackage{cleveref}             
\usepackage{fancyhdr}
\usepackage{multirow}
\usepackage{rotating}
\usepackage{xr} 
\usepackage{xcite}
\usepackage{setspace} 
\usepackage{tabularx}
\usepackage{xcolor}
\usepackage{tikz}
\usepackage{rotating}
\usetikzlibrary{shapes.geometric, arrows, positioning,calc, fit}

\tikzstyle{phases} = [rectangle, rounded corners, minimum width = 4cm, minimum height = 1cm, text centered, draw = black, fill = gray!20]
\tikzstyle{simul} = [rectangle, rounded corners, minimum width = 4cm, minimum height = 1cm, text centered, draw = black, fill = orange!30]
\tikzstyle{realworld} = [rectangle, rounded corners, minimum width = 4cm, minimum height = 1cm, text centered, draw = black, fill = teal!30]

\definecolor{pcolor}{HTML}{D6EAF8}  
\definecolor{mcolor}{HTML}{FEF9E7}  
\definecolor{pmcolor}{HTML}{D5F5E3} 

\newcolumntype{L}[1]{>{\RaggedRight\arraybackslash}p{#1}}
\newcolumntype{C}[1]{>{\centering\arraybackslash}p{#1}}
 
\newcommand{\cyes}{X}
\newcommand{\cno}{}

\usepackage{titlesec}
\titleformat{\subsection}
  {\normalfont\large\bfseries\itshape}  
  {\thesubsection}                   
  {0.6em}                            
  {}                                 

\begin{document}
\pagenumbering{gobble}
\def\spacingset#1{\renewcommand{\baselinestretch}%
	{#1}\small\normalsize} \spacingset{1}

\begin{center}

\begin{Large}
\textbf{Survival prediction in oncology with incomplete clinical covariates: a systematic evaluation of imputation strategies across prognostic models.
}
\end{Large}

\vspace{0.7cm}

Maria Thurow${}^{1,2}$, and Markus Pauly${}^{1,2}$\\[2ex]
\noindent${}^{1}$ Department of Statistics, TU Dortmund University, Dortmund, Germany\\
\noindent${}^{2}$ UA Ruhr, Research Center Trustworthy AI, Dortmund, Germany\\

\end{center}
\vspace{0.7cm}

\begin{abstract}
\noindent\textbf{Purpose:}
Missing covariates are common in clinical studies and their handling is important for subsequent analyses, such as prediction. 
We conducted a systematic simulation study to compare the effect of commonly used imputation methods on the predictive performance of survival models. \\
\textbf{Methods:} Our simulation study is based on two breast cancer datasets: GBSG and METABRIC. 
We artificially induce missing data (10\,\%, 30\,\%, and 50\,\%) under MCAR, MAR, and MNAR mechanisms, using missing patterns from clinical studies to reflect realistic scenarios. We applied seven imputation strategies (missRanger, mixgb, both with and without Pmm, two versions of Multiple Imputation by Chained Equations, and naive imputation). 
To reflect clinical practice, where predictions are made for individual patients with potentially missing covariates, we developed the imputation and subsequent prediction models (Cox, penalised Cox, CoxBoost, Royston-Parmar, and Random Survival Forests) on the training data only and applied them to individual patients in the test data. 
Predictive performance was evaluated using the C-index, the integrated Brier score, and the 3-year Brier score, with performance on the original complete data serving as a reference. We also investigate subgroups of younger patients.\\
\textbf{Results:} Overall, settings with higher missing rates reduce predictive performance, while differences between missingness mechanisms were generally small in terms of median performance. The combination of Random Survival Forests with missRanger or mixgb without Pmm generally performed best. Adding Pmm lead to worse results, especially for missRanger. In particular, combinations with naive imputation, the two MICE approaches, and missRanger with Pmm exhibited the worst predictive performances.\\
\textbf{Conclusion:} In our single-imputation prediction setting, tree-based imputation ensembles without Pmm enerally yielded the best predictive performance.\\[2ex]
\noindent{\textbf{Keywords: Missing Data, Simulation Studies, Survival Analysis, Oncology, Survival Prediction}}
\end{abstract}

\vspace{0.5cm}

\noindent Corresponding author: Maria Thurow, Department of Statistics, TU Dortmund University, 44221 Dortmund, Germany. E-mail: maria.thurow@tu-dortmund.de.

\newpage
\pagenumbering{arabic}

\def\spacingset#1{\renewcommand{\baselinestretch}%
	{#1}\small\normalsize} \spacingset{2}
\section{Introduction}\label{sec:introd}
Accurate survival prediction is important for clinical decision-making and risk stratification in oncology. Besides the Cox model, other methods such as Random Survival Forests and boosting methods are increasingly used to predict patient outcomes. 
Developing and applying these models often requires handling incomplete clinical covariate data. 

Missing covariate values are common in clinical research and can arise from different sources, e.g., study design, non-response, or incomplete documentation. A systematic review of 148 clinical studies \cite{Carroll2020} found that on average 32\,\% of patients had at least one missing covariate value. More than 50\,\% of the studies used complete-case analysis, excluding patients with at least one missing value. While straightforward to implement, this deletes potentially important information, reduces the available sample size, and may introduce bias \cite{White2009}.

Imputation methods offer an alternative. Common approaches are multiple imputation by chained equations (MICE) as well as tree-based methods such as missRanger and mixgb. Existing studies have already compared some of these imputation methods in different survival and other contexts. In particular, \cite{Bonneville2022,Guo2021,Haensch2022,Marshall2010} focussed on inference after imputation 
or the accuracy of imputed covariates in Cox models.
For clinical prediction, it is important how imputation affects the predictive performance of the prognostic model. However, accurate imputation of missing covariate values does not necessarily translate into better predictive performance, see, e.g., \cite{Deforth2024,Digitale2025,ramosaj2022relation, Thurow2021ImputationSJIAOS, thurow2024assessing} for 
other predictive tasks outside survival analysis. 
Recent studies have investigated the impact on predictive performance on survival models 
\cite{Abbott2023,Bonneville2022,ElBadisy2024, Mertens2026}. However, they have typically focused on a small number of prediction models, missing-data scenarios, or performance measures. Table \ref{tab:motivation} in Appendix \ref{app:motivation} gives an overview of related studies.

The TRIPOD+AI guidelines \cite{collins2024tripod} explain the importance of transparently reporting how missing data are handled during model development and evaluation, as well as how missing covariate values should be addressed when implementing a prediction model. 
Our simulation study addresses the lack of a broader systematic and realistic comparison by evaluating seven commonly used imputation strategies in combination with five 
survival prediction models under three different missing 
mechanisms (MCAR, MAR, and MNAR) and missingness rates 
(10\,\%, 30\,\%, and 50\,\%). In particular, we investigate 
whether the relative performance of imputation methods 
depends on the choice of survival prediction model, the 
underlying missingness mechanism, or the extent of 
missingness. Predictive performance is evaluated in terms of discrimination (C-index) and overall prediction error (Brier scores). To mimic clinical deployment, imputation methods are fitted on training data and subsequently applied  to test data without using outcome information  \cite{Sisk2023}. This approach differs from  previous studies \cite{Abbott2023, ElBadisy2024}, 
in which test data were imputed separately or the handling of missing covariates in test data was not explicitly described.

Although performing well with respect to predictive performance in a previous study \cite{Bonneville2022}, SMC-FCS is not included in this study since it requires the specification of an outcome model, whereas our focus is on imputation methods that can be applied independently of the choice of the subsequent survival prediction model. In addition, SMC-FCS uses the outcome for imputation, which is not given for new observations with missing covariates. The simulation study is based on two real-world breast cancer datasets, METABRIC and GBSG. Additional sensitivity analyses are conducted in subsets of patients younger than 50 years. By examining these factors jointly, we aim to guide imputation choices for survival prediction research in oncology.

\section{Datasets}\label{sec:data_sets}
Our simulation study is based on two breast-cancer datasets. The METABRIC dataset (Molecular Taxonomy of Breast Cancer International Consortium) \cite{Metabric2012} is a large genomic and clinical cancer database available at the website cBioPortal \cite{Cerami2012}. It consists of around 2,500 observations and 39 variables. The event indicators (\texttt{relapseFreeStatus} and \texttt{overallSurvivalStatus}) as well as the respective time variables were merged into one time and one status variable. The status was set to $1$ if one of the indicators (\texttt{relapseFreeStatus} or \texttt{overallSurvivalStatus}) equals 1. The new time variable is set to the overall survival time if ${\texttt{overallSurvivalStatus} = 1} $ and to the relapse-free survival time if no overall event was observed.
To obtain a complete dataset for the simulation study, we excluded observations with missing values and removed non-informative variables, such as patient identifiers. We additionally removed four constant variables, as well as variables that have categories with a low number of observations or contain information that is also included in other variables (like \texttt{her2StatusMeasuredBySnp6}, which is similar to \texttt{her2Status}). Complete data allows us to introduce missingness under controlled conditions and assess the impact of different imputation methods on survival prediction. This resulted in a dataset with 1,085 observations and 20 variables (including the event time and indicator). The patients’ characteristics are shown in Table \ref{tab:patient_char}.

\begin{table}[h]
\centering
\caption{Characteristics of the patients from the METABRIC dataset.}
\label{tab:patient_char}
\begin{tabular}{lrr}
\toprule\toprule
\textbf{Characteristic} & \textbf{$n$ (\%)} & \textbf{Median [IQR]} \\
\midrule
Patients, total & 1085&\\
\addlinespace
\textit{Demographics} & &\\
Age at diagnosis (years) & &60.99 [18.94]\\
\quad $\leq50$ & 250 (23.04\,\%)&\\
\quad $> 50$ & 835 (76.96\,\%)&\\
\addlinespace
\textit{Tumor} & &\\
Tumor size (mm) & &22 [13]\\
Tumor stage & &\\
\quad Stage I & 368 (33.92\,\%)&\\
\quad Stage II & 619 (57.05\,\%)&\\
\quad Stage III+ & 98 (9.03\,\%)&\\
Histologic grade & &\\
\quad Grade 1 & 86 (7.93\,\%)&\\
\quad Grade 2 & 429 (39.54\,\%)&\\
\quad Grade 3 & 570 (52.53\,\%) &\\
ER positive & 840 (77.42\,\%)&\\
HER2 positive & 134 (12.35\,\%)&\\
\addlinespace
\textit{Treatment} & &\\
Chemotherapy & 240 (22.12\,\%) &\\
Hormone therapy & 665 (61.29\,\%) &\\
\addlinespace
\textit{Outcome} & &\\
Events& 667 (61.47\,\%)&\\
Recurrence-free survival (months) & & 111.10 [123.43]\\
\bottomrule\bottomrule
\end{tabular}
\end{table}

The second dataset is the German Breast Cancer Study Group (GBSG), which is available through the R package \texttt{survival} \cite{survival-package}. The dataset consists of 11 variables (including the time and event indicator) on 686 observations. No missing values were present in the available dataset. A summary of the patients' characteristics is shown in Table \ref{tab:patient_char_gbsg} in Appendix \ref{app:GBSG}. It was included to assess the robustness of our findings in a smaller, lower-dimensional dataset. 
Detailed GBSG results are presented in Appendix \ref{app:GBSG} and are only referred to in the paper.

To assess the robustness of our analysis in smaller, and clinically distinct, populations, we also conduct a simulation study for patients aged below 50 years. Patient characteristics can be found in Tables \ref{tab:patient_char_metabric_young} (METABRIC), and \ref{tab:patient_char_gbsg_young} (GBSG) in the Appendix.

\section{Imputation Methods}\label{sec:imp_methods}

We compare seven commonly used imputation strategies, including approaches that have performed well
in other prediction settings \cite{Deforth2024, ElBadisy2024,Buczak2023}. Following \cite{Albu2025}, we only consider imputation methods that (1) can be applied to single new observations and (2) do not depend on the outcome. A summary of related work, including prediction and modelling settings, can be found in Table \ref{tab:motivation} in Appendix \ref{app:motivation}.

All imputation methods were largely used with their default parameters to represent the application by a user without knowledge in this area.
Multiple imputation can account for imputation uncertainty by generating multiple imputed datasets, which is of particular importance for inference. As we focus on prediction after imputation, we generate one complete dataset per iteration with both single and multiple imputation methods. This also ensures comparability.

As a benchmark, we use naive imputation, which imputes missing values by the mean (metric variables) or mode (categorical variables) of the observed values. A commonly used imputation method is Multiple Imputation by Chained Equations (MICE) \cite{mice}. We use MICE with the options predictive mean matching (MICE.Pmm) and Random Forest (MICE.RF). We additionally use four other tree-based imputation methods. Two are based on the \texttt{ranger} R package \cite{ranger}: \texttt{missRanger} \cite{missRanger} with and without additional predictive mean matching (MR.Pmm and MR). The other two are imputation methods based on XGBoost \cite{Chen2016XGBoost}: The method is implemented in the R package \texttt{mixgb} \cite{Deng2023mixgb}. We again use both versions, with and without predictive mean matching (mixgb.Pmm and mixgb). For both Pmm-versions we chose $\texttt{pmm.k} = 3$.
In addition, we conducted a complete case analysis. Due to convergence problems at higher missing rates, the results are only included 
for the 10\,\% missingness setting in Appendix \ref{app:cca} .
\section{Survival Models}\label{sec:surv_models}
We use five different prognostic survival models to evaluate the imputation methods.
Besides the Cox Proportional Hazards Model (Cox), we also use a penalised version of this model (with lasso penalisation), which is implemented in the R package \texttt{glmnet} \cite{Friedman2010}. We chose the regularisation parameter using the built-in cross-validation function.
The third survival model is the Royston-Parmar model which uses cubic splines for modelling (R package \texttt{flexsurv}) \cite{Jackson2016flexsurv}. 
We also include the Random Survival Forest (R package \texttt{randomForestSRC}) \cite{RF-SRC2025} and \texttt{CoxBoost}, which fits Cox models via likelihood boosting \cite{Binder2008}. As for the penalised Cox model, the optimal number of boosting steps for CoxBoost was determined via the built-in cross-validation function.

\section{Simulation Study}\label{sec:simulation}
To evaluate the performance of the presented imputation methods under different settings, we conducted a simulation study for both previously described datasets. 
\subsection{Missing Data Generation (Amputation)}
Missing values can occur under different mechanisms \cite{Little_rubin2019}. In this simulation study, we generated missing values under Missing Completely at Random (MCAR), Missing at Random (MAR), and Missing Not at Random (MNAR) 
mechanisms at missing rates of 10\,\%, 30\,\%, and 50\,\% in the covariates (i.e.  each variable contains 10\,\%, 30\,\%, or 50\,\% missing values).
For MAR and MNAR, two variable-specific missingness models were implemented per dataset, while missingness in the remaining covariates was generated under MCAR, see Appendix~\ref{app:miss_mech} for concrete details on the missing models.

\noindent \textbf{Missing Completely At Random (MCAR)}
Under MCAR missingness does not depend on any observed or unobserved information of the data set. In this simulation study, we used the \texttt{R} function \texttt{generateNA()} from the \texttt{missRanger} package which randomly selects  single cells and sets them to missing. The probability of a value being set to missing is equal to the missing rate.

\noindent \textbf{Missing At Random (MAR)}

Under MAR missingness of the values depends on other (observed) values of the data set. We base the dependencies for the MAR mechanisms on the results of \cite{Yang2021} who found out that patients with more severe sicknesses tend to have more missing values.

\noindent\textbf{Missing Not At Random (MNAR)}

Under MNAR, the probability of missingness may depend on information that is not available from the data (either due to another unobserved variable or due to the values themselves). 
Our MNAR scenarios are motivated by the occurrence of missing estrogen and progesterone values in breast cancer studies \cite{Ibrahim2012}.

\subsection{Simulation Setup}
\begin{figure}[h]
    \centering
    \includegraphics[width = \textwidth]{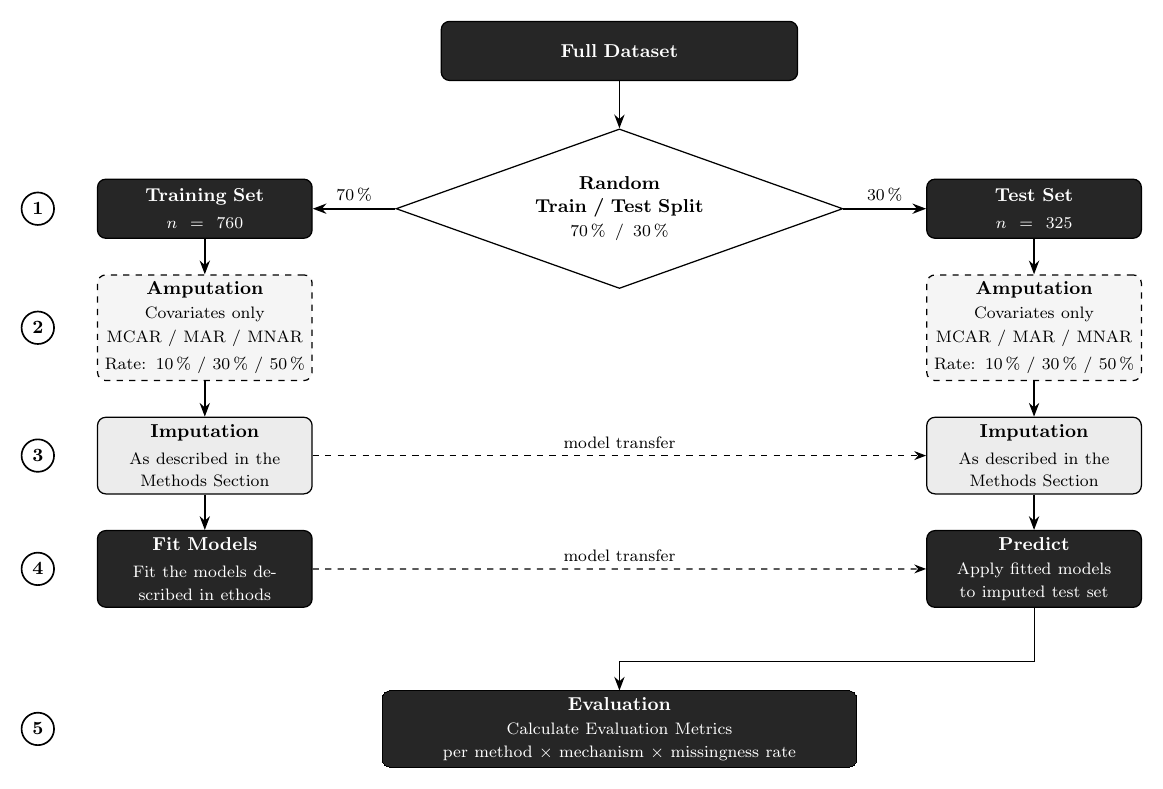}
    \caption{Flowchart of the Simulation Study. Step 1--5 are repeated 100 times.}
    \label{fig:flowchart}
\end{figure}

The simulation study was designed and reported following the ADEMP framework \cite{Morris2019}. The estimand of interest is the expected out-of-sample predictive performance of each imputation-prediction combination under the respective simulation scenario. 
For each combination of dataset (4: GBSG and METABRIC and their subsets of patients up to the age of 50 years), missingness mechanism (3), and missing rate (3), we performed 100 simulation repetitions. Each repetition consisted of five steps:  \begin{enumerate}
    \item The dataset was randomly split into a training and a test set (70/30).
    \item We generated missing values in the covariates, separately in the training and test set as described above.
    \item All imputation methods  (naive imputation, MICE.RF, MICE.Pmm, MR, MR.Pmm, mixgb, mixgb.Pmm) were fitted on the training data and subsequently applied to impute both sets, reflecting a realistic prediction setting. This results in seven imputed train and seven imputed test sets. In addition, the original complete datasets (without missing values) and a complete case analysis were used as a reference, resulting in nine pairs of training and test sets.
    \item Survival prediction models were fitted to each of the nine training sets.
    \item Predictive performance was assessed on the corresponding test sets using the C-Index \cite{HARRELL1996} 
to measure discrimination and the Integrated Brier Score (IPCW) \cite{Graf1999, Gerds2006}, and the Brier Score at three years (IPCW) to measure overall predictive accuracy. Concrete formulas for the evaluation criteria can be found in Appendix \ref{app:formulas}.
\end{enumerate}
The steps 1--5 are repeated $100$ times. Figure \ref{fig:flowchart} illustrates the simulation workflow.


For the simulation study on the full datasets, the maximum Monte Carlo Standard Error (MCSE) was $0.004$ (C-Index: 0.004, Integrated Brier Score: 0.002, and Brier Score at three years: 0.002).
For the analysis on the sub-dataset of patients up to the age of 50 years, the maximum MCSE was 0.061 (C-Index: 0.061, Integrated Brier Score: 0.020, and Brier Score at three years: 0.022).
\section{Simulation Results}\label{sec:results}

We present the results for METABRIC for the full dataset and the subset of patients aged up to 50 years ($n=250$), focusing on the C-index and 3-year Brier score under MAR and MNAR with 30\,\% missingness. Results for all other scenarios, the GBSG dataset, and the integrated Brier score are provided in Appendix \ref{app:plots}. Throughout, performance on the original complete data is included as a reference in the plots.

\subsection{Analysis on the complete dataset}

While conducting the simulation study, convergence issues of the Royston-Parmar model occurred in 22 of the 7200 METABRIC fits. The results for this model are shown based on the successful convergences.

\begin{figure}[h]
    \centering
    \includegraphics[width=\textwidth]{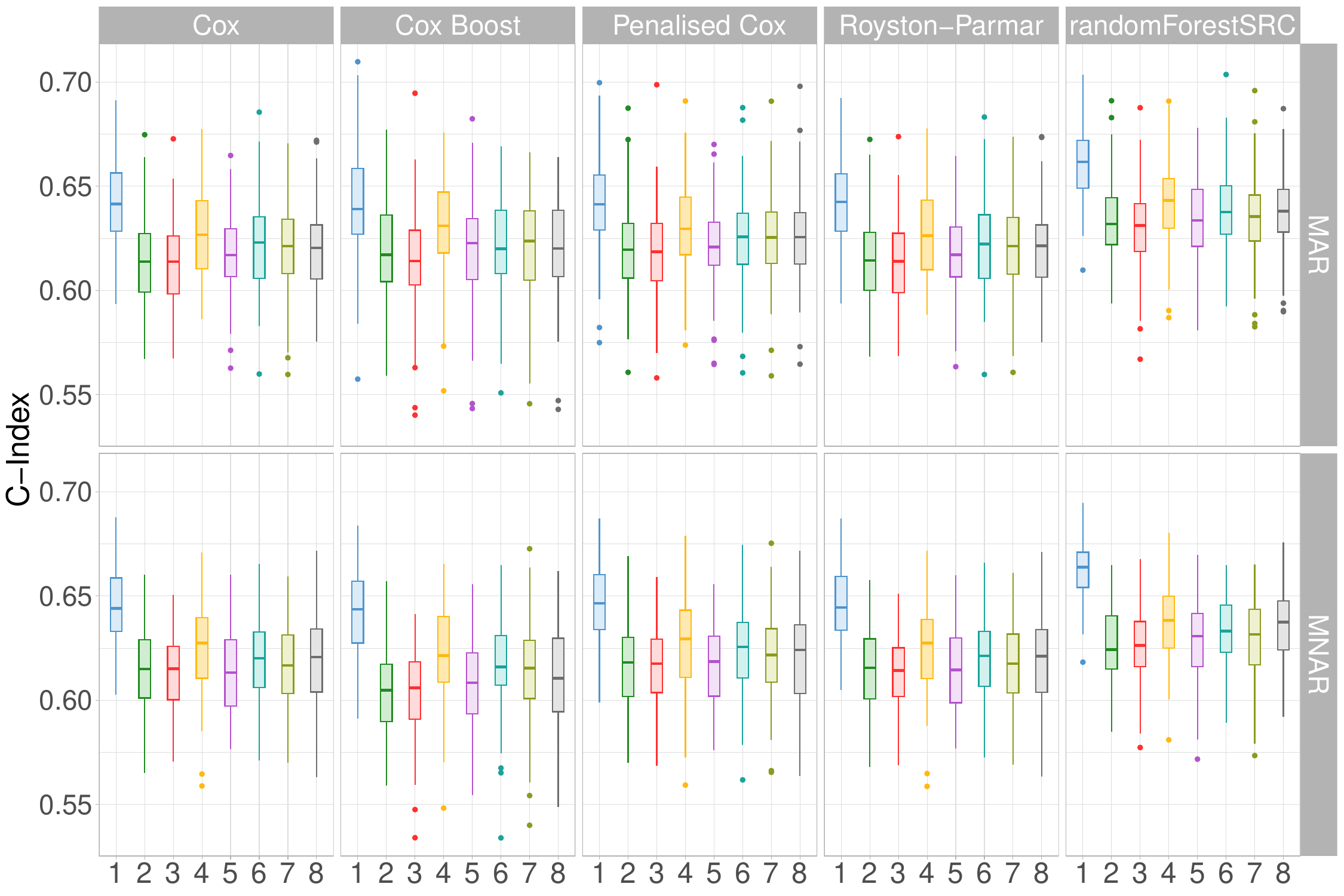}
    \caption{Boxplots of the estimated \textbf{C-index} on the test sets for METABRIC under MAR and MNAR with 30\,\% missingness 
    stratified by imputation and survival models.\\
    1: Reference, 2: MICE.Pmm, 3: MICE.RF, 4: MR, 5: MR.Pmm, 6: mixgb, 7: mixgb.Pmm, 8: Naive}
    \label{fig:cindex_metabric}
\end{figure}

Figure \ref{fig:cindex_metabric} shows Boxplots 
of the estimated \textbf{C-index} of the prognostic models, evaluated on the respective test sets across simulation iterations within each setting. A value close to 1 refers to a high concordance, while values closer to 0.5 suggest results that are no better than random assignment.

It can be seen that for most survival and imputation methods, the median of the C-index is between 0.6 and 0.7. For the MNAR mechanism, the values are slightly lower, indicating slightly lower model discrimination. When studying the ratio of MAR over MNAR values for summary statistics (see Table \ref{tab:metabric_cindex} in Appendix \ref{app:plots}), it can be seen that the median values are mostly around 1--2\,\% higher for the MAR mechanism. MICE.Pmm shows the largest differences with median values under MAR being up to 2.3\,\% larger. For the IQR, a larger variability is observable. In particular, for the Cox model, the IQR values for MICE.Pmm and MICE.RF are 16.2\,\% and 18.5\,\% higher under MAR mechanism compared to MNAR. For missRanger, however, the IQR values for the MAR are around 28\,\% lower than for MNAR.

Differences between the survival prediction models are small with Random Survival Forests leading to slightly higher median C-indices. Among the imputation methods, missRanger performs best, consistently achieving the highest median C-indices for all survival models. Interestingly, missRanger with predictive mean matching leads to lower C-indices. 
Also for 
mixgb, adding Pmm leads to slightly lower discrimination. 
The lowest C-indices were observed for the naive imputation, followed by the two MICE approaches. In fact, MICE.RF generally performs worse than the other random forest-based imputation methods.

\begin{figure}[h]
    \centering
    \includegraphics[width=\textwidth]{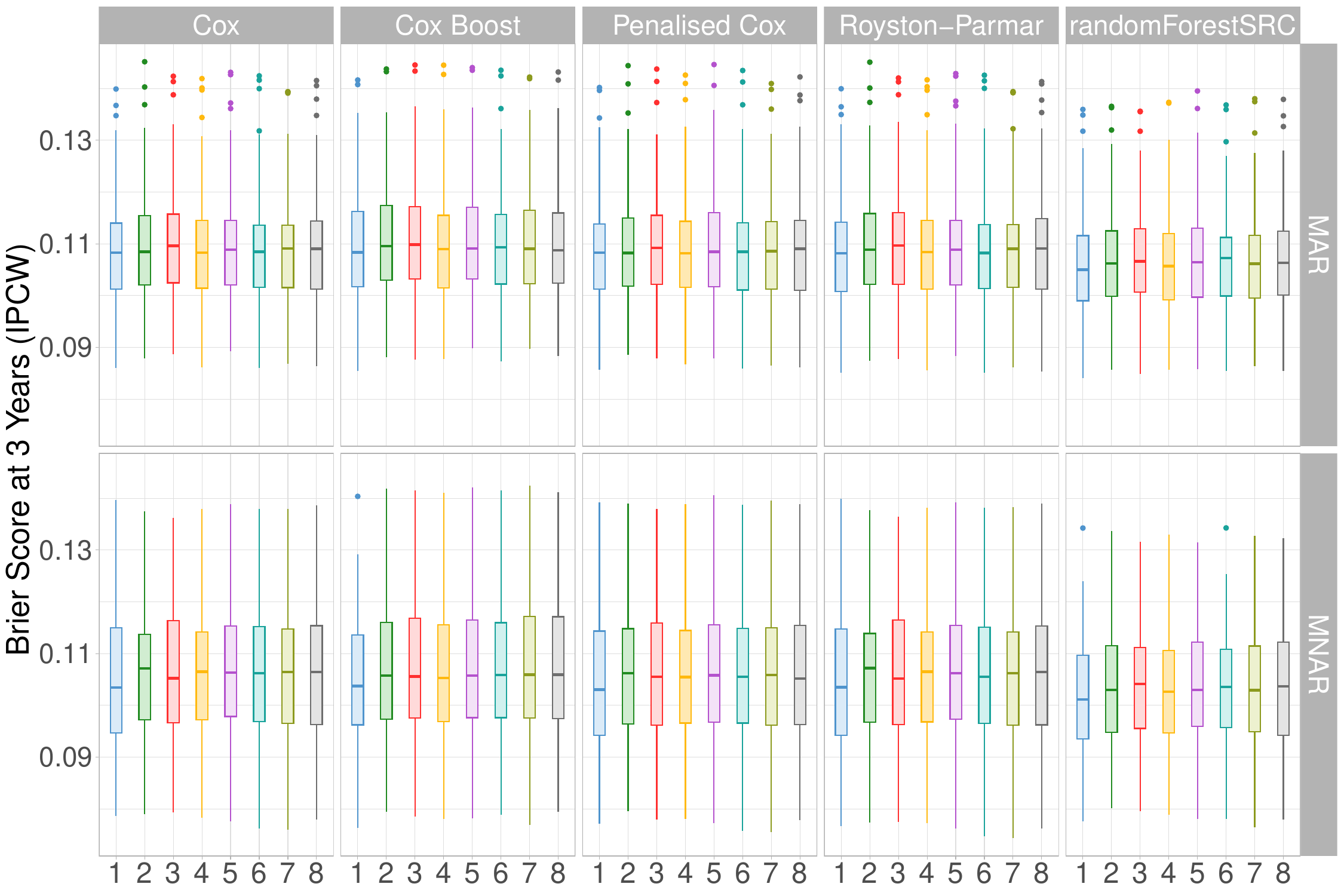}
     \caption{Boxplots of the estimated \textbf{Brier Score at three years} on the test sets for METABRIC under MAR and MNAR with 30\,\% missingness 
    stratified by imputation and survival models.\\
     1: Reference, 2: MICE.Pmm, 3: MICE.RF, 4: MR, 5: MR.Pmm, 6: mixgb, 7: mixgb.Pmm, 8: Naive}
    \label{fig:3year_metabric}
\end{figure}

When considering the Brier Score at three years, a value close to zero would show a high accuracy, meaning that the predicted survival probability is close to the actual survival status. Figure \ref{fig:3year_metabric} shows the corresponding boxplots.
As for the C-index, Random Survival Forests outperform the other survival models in terms of median performance. For most survival models, differences between imputation methods are small. For Random Survival Forests, the combination with missRanger again leads to the best results, i.e. lowest median Brier scores, followed by its combination with mixgb. 

Both MICE approaches and naive imputation yield slightly higher median Brier scores than missRanger and mixgb for most survival models, with their relative performance varying across models and missingness scenarios. Differences (in the median) between the MAR and MNAR are rather small. The ratios for some summary statistics for the Brier score at three years can be found in Table \ref{tab:metabric_brier} in Appendix \ref{app:plots}. For all survival models and imputation methods, the mean and median Brier score is around 3\,\% higher for the MAR compared to the MNAR. The IQR differs more between the two missingness mechanisms. Here, the values are around 30\,\% lower for the MAR compared to the MNAR mechanism.

\subsection{Analysis of patients aged below 50 years}
To assess the robustness of our findings in smaller datasets, we repeated the simulation study for  the subgroup of patients aged 50 years or younger ($n=250$).
Convergence problems occurred in 6261 of 7200 Royston-Parmar model fits. Given this high failure rate of approx 87\%, this model was excluded from the subgroup analysis.

\begin{figure}[h]
    \centering
    \includegraphics[width=1\textwidth]{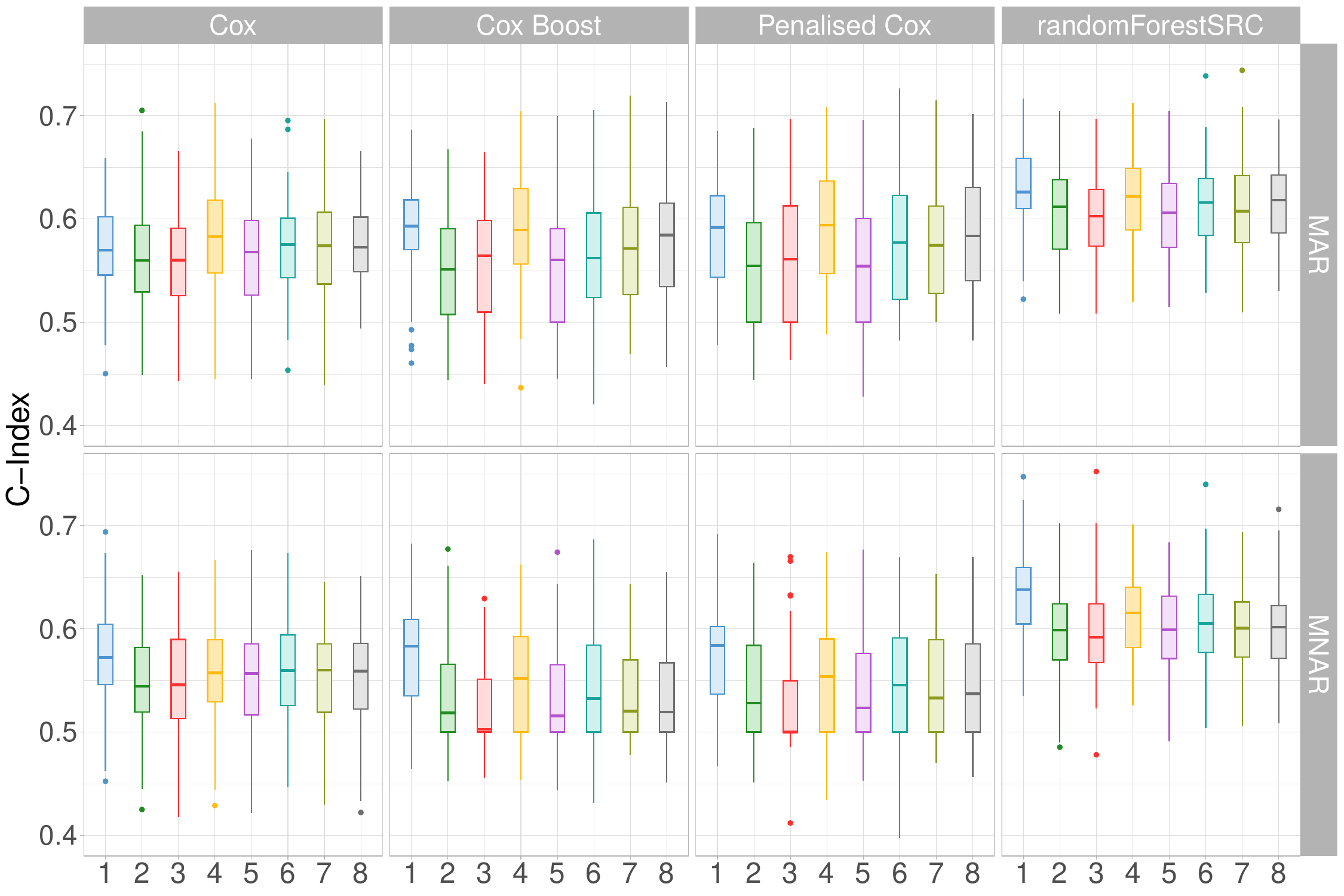}
     \caption{Boxplots of the estimated \textbf{C-index} on the test sets for patients up to the age of 50 from the METABRIC dataset under MAR and MNAR with 30\,\% missingness 
    stratified by imputation and survival models.\\
     1: Reference, 2: MICE.Pmm, 3: MICE.RF, 4: MR, 5: MR.Pmm, 6: mixgb, 7: mixgb.Pmm, 8: Naive}
    \label{fig:cindex_metabric_young}
\end{figure}

Figure \ref{fig:cindex_metabric_young} shows boxplots of the estimated C-indices for the METABRIC subgroup. The results differ from those on the complete dataset. As before, differences in median C-indices between the missingness mechanisms are small. 
Again, the highest median C-indices are observed for the Random Survival Forest, followed by the penalised Cox model. The results for CoxBoost are the worst, with the classical Cox model performing slightly better.

For almost all models, missRanger achieves the highest median C-indices. For CoxBoost and the penalised Cox model, mixgb and mixgb.Pmm perform equally well, and even the naive imputation performs better than some of the other methods. As before, missRanger with Pmm performs much worse than the version without Pmm, and the MICE methods perform equally well for the different models. Despite the small differences in median C-indices between MAR and MNAR, substantial differences in the IQR are observed for younger patients (see Table \ref{tab:metabric_cindex_young} in Appendix \ref{app:plots}). For the Cox model and missRanger with Pmm, the IQR under MAR is 2.266 as high as for MNAR, wheres for mixgb.Pmm, it is less than half that under MNAR.

\begin{figure}[h]
    \centering
    \includegraphics[width=1\textwidth]{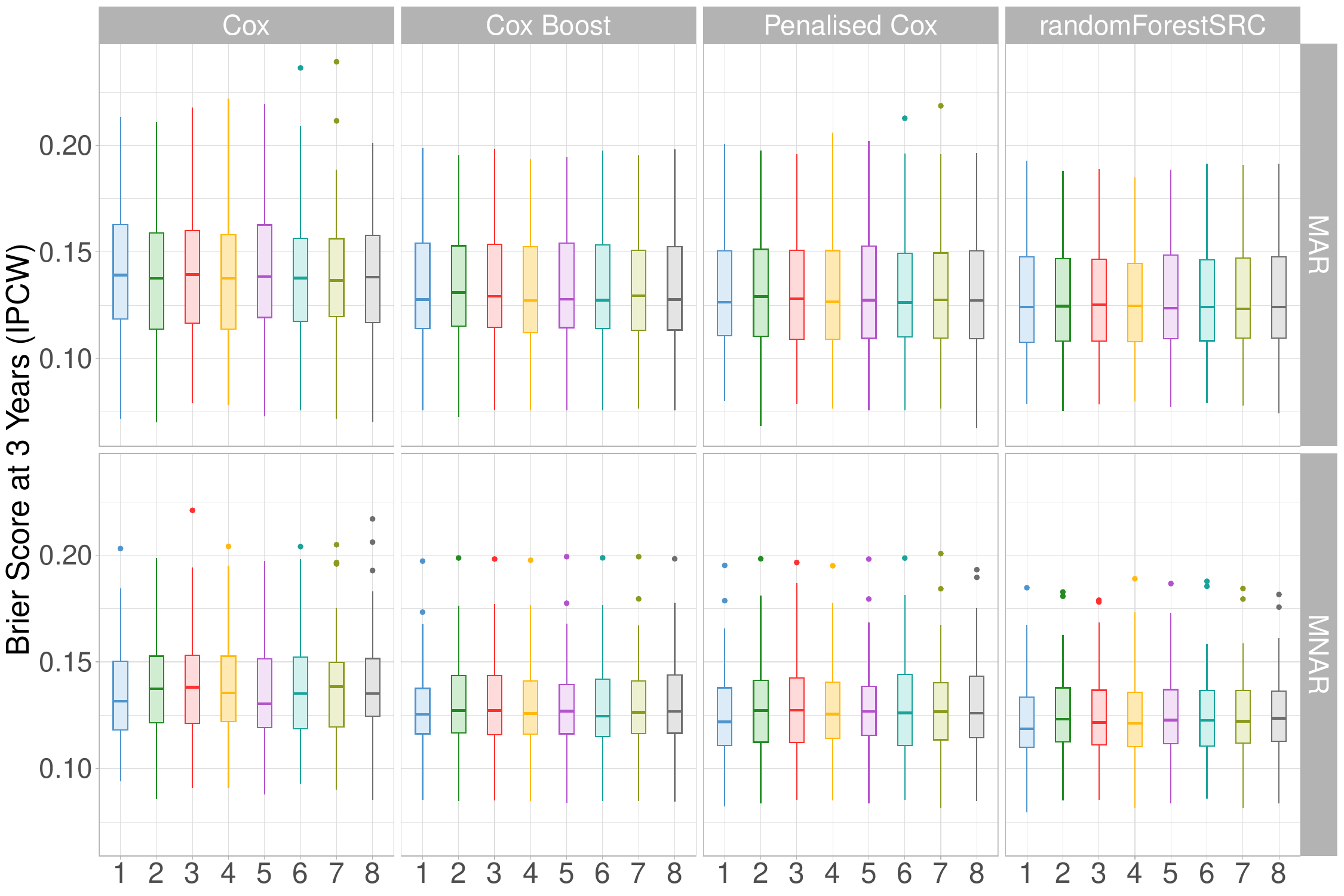}
     \caption{Boxplots of the estimated \textbf{Brier Score at three years} on the test sets for patients up to the age of 50 from the METABRIC dataset under MAR and MNAR with 30\,\% missingness 
    stratified by imputation and survival models.\\
     1: Reference, 2: MICE.Pmm, 3: MICE.RF, 4: MR, 5: MR.Pmm, 6: mixgb, 7: mixgb.Pmm, 8: Naive}
    \label{fig:3ysurv_metabric_young}
\end{figure}

When looking at the Brier Score at three years in younger patients, the  differences are no longer as visible. The boxplots for the results for the patients aged up to 50 are displayed in Figure \ref{fig:3ysurv_metabric_young}. For almost all models, no large differences between the imputation and survival models can be observed.

Only for the classical Cox model, the results differ slightly between the imputation methods. However, no method clearly outperforms the others. Under MNAR, missRanger with Pmm shows a slightly better performance, whereas under MAR, the other methods perform equally well. While no larger differences between the two missingness mechanisms are apparent, they become more visible when considering the ratios of the medians and IQRs (see Table \ref{tab:metabric_brier_young} in Appendix \ref{app:plots}). Median Brier scores are around 2--10\,\% higher under MAR compared to MNAR. For the IQR the variability of the differences is much higher. For the penalised Cox model with mixgb, e.g., the IQR under MAR mechanism is four times as high as under MNAR, indicating a lower variability of the Brier Score values under MNAR in this setting. However, the differences are not that high for all survival models and imputation methods. For most other combinations, the IQRs are around 40\,\% higher for under MAR compared to MNAR.

\subsection{Summary of the GBSG Results}
Detailed GBSG results can be found in Appendix \ref{app:GBSG}. 
The comparison shows similar tendencies to those observed for METABRIC but differ more between the missing mechanisms. For the C-Index on the whole dataset, median values are slightly higher under MAR than under MNAR (around 0.1--0.3\,\%). IQR differences are more pronounced: for  MICE.Pmm with the Cox model, the IQR is 17.5\,\% lower under MAR than under MNAR, whereas for mixgb.Pmm with Cox, it is 36,1\% higher. A similar pattern is also observed for the Brier Score at three years, although the differences are slightly lower. For the younger patients, the differences between the missing mechanisms are similar to those observed for the complete dataset.
\section{Discussion}\label{sec:discussion}
We conducted a systematic simulation study to assess the impact of seven imputation strategies on the performance of five survival-prediction models when covariates are missing. The study is based on two breast cancer datasets (METABRIC and GBSG) and we considered three missing mechanisms (MCAR, MAR, MNAR) and missing rates (10\,\%, 30\,\%, 50\,\%). Predictive performance was evaluated using the C-index, integrated Brier score, and 3-year Brier score. To assess robustness towards smaller sample sizes, we additionally conducted a subgroup study with patients aged below 50 years.

\subsection*{Predictive performance}
Across scenarios, Random Survival Forests generally achieved the best discrimination and overall predictive accuracy using their default configuration.
Regarding the imputation methods, missRanger without predictive mean matching (Pmm) generally yielded the best predictive performance, followed by mixgb without and with Pmm. Adding Pmm tended to decrease predictive performance. 
Differences between imputation methods were generally smaller for the Brier scores than for the C-index. 




\subsection*{Subgroup analysis}
The subgroup analysis showed similar results and largely confirmed the findings from the full dataset. Due to the smaller sample size ($n=250$), the results show higher variability, particularly for the C-index. missRanger in combination with Random Survival Forests again achieved the best discrimination. For the Brier scores, no large differences between survival models and imputation strategy could be observed.

\subsection*{Missing data mechanisms}
The performance ranking of the imputation methods remained mostly stable across missingness mechanisms. Discriminative performance tended to decrease slightly under MNAR compared with MCAR and MAR. However, these differences were small, suggesting that the methods considered are not strongly affected by the considered MNAR settings.

\subsection*{Strengths and Limitations}
A particular strength of our study is the clinically relevant prediction setting. 
Imputation and survival models were developed using training data only, and subsequently applied to individual patients with missing covariates, without relying on outcome information or data from other test patients. 
While the simulation study covers a large number of scenarios and models, it still has several limitations. 
First, we could not compare all survival models for all settings. In particular, the Royston-Parmar model had convergence problems, especially in the subgroup analyses, where it had to be excluded. 
Moreover, the complete-case analysis was often infeasible, especially for missing rates $\geq 30\%$ due to insufficient numbers of complete observations.
Second, the simulated MAR and MNAR scenarios involved dependencies for only two covariates per dataset, while missingness in the remaining covariates was generated under MCAR. 
More complex missingness, including dependencies on the outcome, may lead to different results.
Third, our study was restricted to two breast-cancer datasets (METABRIC and GBSG) and for the METABRIC dataset, incomplete observations were removed.
Further studies using larger real-world datasets, synthetic data, and data from other clinical fields would be needed to assess the robustness of our findings. 
Fourth, the survival models were evaluated using their default configurations. 
Hyperparameter tuning might improve predictive performance and potentially change the recommendations.

\subsection*{Future Work}
Future work should investigate more complex MAR and MNAR mechanisms, including outcome-dependent missingness mechanisms and varying missingness rates across covariates. 
Moreover, even more realistic amputation scenarios could be generated by learning empirical missingness patterns in real-world datasets with regression models.
In addition, further studies using larger datasets, 
realistic and diverse survival simulation models \cite{Dormuth2023,Thurow2026Survival}, and data from other clinical domains are needed to assess the generalisability of our findings and thus allow broader recommendations.




\section*{Acknowledgements}
The authors gratefully acknowledge the computing time provided on the Linux HPC cluster at TU Dortmund University (LiDO3), partially funded in the course of the Large-Scale Equipment Initiative by the German Research Foundation (DFG) as project 271512359. The HPC cluster LiDO3 at TU Dortmund University is a heterogeneous computing cluster with 30\,TB RAM and 8,160 CPU cores spread over 366 nodes.

\noindent\textbf{Funding}\\
The work of Markus Pauly and Maria Thurow was supported by the Deutsche Forschungsgemeinschaft (DFG, German Research Foundation) - PA 352692197. Moreover, this work has been partly supported by the Research Center Trustworthy Data Science and Security (\url{https://rc-trust.ai}), one of the Research Alliance centers within the University Alliance Ruhr (\url{https://uaruhr.de}).

\noindent\textbf{Conflicts of Interest}\\
The authors have declared no conflict of interest.

\bibliographystyle{vancouver}
\bibliography{literatur.bib}

\newpage

\renewcommand{\thesection}{A}
\numberwithin{figure}{subsection}
\numberwithin{table}{subsection}
\section{Appendix}
\renewcommand{\thesubsection}{A\arabic{subsection}}

\subsection{Literature Overview}\label{app:motivation}

\begin{table}[h]
\small
  \centering
  \caption{Overview of some motivating literature that is in the field of this paper.}
  \label{tab:motivation}
  \begin{tabular}{L{2.25cm} L{2.5cm} L{2.5cm} L{2.5cm} C{0.7cm} C{0.7cm} C{0.7cm} L{1.5cm}}
    \toprule
    \multirow{2}{*}{\textbf{Publication}} &
    \multirow{2}{*}{\textbf{Best Imputer}} &
    \multirow{2}{*}{\textbf{Model}} &
    \multirow{2}{*}{\textbf{Metrics}} &
    \multicolumn{3}{c}{\textbf{Missing Mechanism}} &
    \multirow{2}{*}{\textbf{Mis. Rate}} \\
    \cmidrule(lr){5-7}
    & & & & {\footnotesize MCAR} & {\footnotesize MAR} & {\footnotesize MNAR} & \\
    \midrule
    \multicolumn{8}{l}{\textbf{Survival outcome (time-to-event)}} \\
    \midrule
    \cellcolor{mcolor}Bonneville et al.\ 2022 & smcfcs and MICE & Cause-specific Cox & MCSE of the Bias & \cyes & \cyes & \cyes & 10\,\%, 50\,\% \\ \hline
    \cellcolor{mcolor}Digitale et al.\ 2025   & LOCF & GBM, Lasso & AUC, MSE & \cyes & \cyes & \cyes & $\approx$ 9\,\%, 18\,\%, 36\,\% \\ \hline
    \cellcolor{mcolor}Guo et al.\qquad 2021        & missForest & Cox PH & RMSE, type-I error & \cyes & \cyes & \cyes & 10--30\% \\ \hline
    \cellcolor{mcolor}Haensch et al.\ 2024    & MICE-SMC & Discrete-time hazard & Bias, Coverage & \cno & \cyes & \cno & $\approx$30\,\% \\ \hline
    \cellcolor{mcolor}Marshall et al.\ 2010$^*$   & MICE.Pmm & Cox PH & Bias, Coverage & \cno & \cyes & \cno & 5--75\% \\ \hline
    \cellcolor{pcolor}Abbott et al. \quad 2023$^*$     & MI-FCS & Random Survival Forest, Multi-State-Model & C-Index, AUC & \cyes & \cyes & \cno & 25--75\% \\ \hline
    \cellcolor{pcolor}El Badisy et al.\ 2024$^*$  & missMDA, MICE-RF & Cox PH & Gower, NRMSE, C-Index & \cno & \cyes & \cno & 30\% \\
    \midrule
    \multicolumn{8}{l}{\textbf{Other outcomes (classification / regression)}} \\
    \midrule
    \cellcolor{pcolor}Buczak et al.\quad 2023     & missForest, miceRF & Random Forest, XGBM & MMCE & \cyes & \cyes & \cno & 10\,\%, 30\,\%, 50\,\% \\ \hline
    \cellcolor{pcolor}Deforth et al.\ 2024    & aregImpute, MICE & Logistic Regression & Brier, C-Stat & \cyes & \cyes & \cyes & 33\,\%, 66\,\% \\ \hline
    \cellcolor{pcolor}Jäger et al.\nocite{Jger2021}\qquad 2021      & Random Forest & -- & RMSE, F1 & \cyes & \cyes & \cyes & 1--50\% \\ \hline
    \cellcolor{pcolor}Ramosaj et al.\ 2022    & missForest, gbm & Random Forest, XGBM & MSE & \cyes & \cno & \cno & 10--80\% \\
    \bottomrule
  \end{tabular}
  \par\vspace{4pt}
  {\footnotesize \colorbox{pcolor}{P} = Prediction;\quad \colorbox{mcolor}{M} = Modelling/Inference
  
  $^*$ Application in Oncology}
\end{table}

\subsection{Missing Mechanisms}\label{app:miss_mech}
As mentioned in the main manuscript, we use the Missing Completely at Random (MCAR), Missing at Random (MAR), and Missing Not at Random (MNAR) mechanisms for artificially introducing missing values. For the Data Matrix $\boldsymbol{X} \in \mathbb{R}^{n\times d}$, where $n\in \mathbb{N}$ is the number of observations and $d \in \mathbb{N}$ is the number of variables affected by the amputation. For each cell in the data set $x_{ij},\ i=1,\dots,n, j=1,\dots,d$, the corresponding probability of being missing is $p_{ij}$. We then draw $m_{ij}$ as a realisation of a binomial random variable $M_{ij} \sim \text{Binom}(1, p_{ij})$. We then define $Mis \coloneqq (m_{ij})_{ij}$ as the matrix indicating missingness.
\subsubsection*{Missing Completely At Random (MCAR)}
 For the MCAR mechanism, $p_{ij}$ is constant $p_{ij} = r$, $\forall i=1,\dots,n,j=1,\dots,d,\ r \in \{0.1,\,0.3,\,0.5\}$.

\subsubsection*{Missing At Random (MAR)}
To generate missing values according to the MAR mechanism, we decided to model the missingness probabilities for the cells using a logistic model \[p_{ij} = \cfrac{1}{1 + e^{-b_{ij}}},\ b_{ij} \in\mathbb{R},\ i=1,\dots,n,\ j=1,\dots,d.\] To determine, how many observations are missing in the respective variable, we first used the function \texttt{generateNA()} to determine numbers of missing values for all variables. This also generates missing values in the variables that are not affected by the MAR mechanism. The variables that should be affected by the MAR mechanism were then further considered. For the remaining variables, the MCAR mechanism was used. For the model covariates, we temporarily imputed missing values with the mean/mode to ensure enough observations to generate an MAR mechanism (especially for high missing rates). After applying the MAR mechanism, we removed those values again. The dependencies were chosen following findings in the literature \cite{Yang2021, Ibrahim2012}. For the model, we chose parameters that lead to 50\,\% missing values in the variable of interest (on the complete data set) to have enough values to sample from. As described above, we then draw values from a binomial distribution with the probabilities of the cells to be missing. If the number of missingness is lower than the target number from \texttt{generateNA()}, additional cells in the variable are drawn completely at random. If the number is higher, we randomly draw the right amount of observations from this variable with an indicator $m_{ij} = 1$.
In the following, the exact parameters for the missingness are presented. For simplicity, we used the variable names instead of variable numbers.

\noindent\textbf{METABRIC}

With an increasing tumour size, the probability of a missing value in the tumour stage is increasing as well.
\[b_{i\ \texttt{tumorStage}} = -5.5 + 0.25 \cdot\texttt{tumorSize}\]
The larger the tumour and the more severe the illness (tumorStage), the higher the probability of a missing value in the number of positive lymph nodes (e.g., due to no extraction because of the severity of the sickness):
\[b_{i\ \texttt{positiveLymphNodes}} = -4 + 0.16 \cdot\texttt{tumorSize} + 0.15 \cdot\mathds{1}_{\{\texttt{tumorStage} =2\}} + 0.25 \cdot\mathds{1}_{\{\texttt{tumorStage} \geq 3\}}.\]
To ensure the MAR mechanism, we first generated missing values in the tumour stage and then in the number of positive lymph nodes.

\noindent\textbf{GBSG}

For the GBSG dataset, we used a similar logic.
For the number of nodes, the tumour size and the severity of the illness both have a positive effect on the missingness:
\[b_{i\ \texttt{nodes}} = -4 + 0.17 \cdot\texttt{size} +0.15 \cdot \mathds{1}_{\{\texttt{grade} =2\}}   +0.25 \cdot \mathds{1}_{\{\texttt{grade} =3\}}.\]

The probability of a missing value in the number of estrogen receptors increases with the age and decreases with the tumour size:
\[b_{i\ \texttt{er}} = -4 + 0.11 \cdot\texttt{age} - 0.05 \cdot\texttt{size}. \]

\subsubsection*{Missing Not At Random (MNAR)}
As for the MAR mechanism, we first generated the target number of missing values in each variable that is affected by the amputation. We then induced the MNAR mechanism as follows. In this simulation study we simulated missing values according to the MNAR mechanism by making the missingness in a variable dependant on the values in this variable. As for the MAR mechanism, the parameters were chosen in a way that they lead to about 50\,\% of missing values and the indicators of the missingness (after drawing from the binomial distribution) were adjusted as described above.

\noindent\textbf{METABRIC}

With a higher number of positive lymph nodes, the probability of a missing value in this variable increases:
\[b_{i\ \texttt{positiveLymphNodes}} = -1 + 1.35 \cdot\texttt{positiveLymphNodes}.\]

For a positive ER status, the probability of a missing value is 0.4. For a negative ER status, it is 0.8:
\[p_{i\ \texttt{erStatus}} = 0.4 \cdot\mathds{1}_{\{\texttt{erStatus} = "positive"\}} + 0.8 \cdot\mathds{1}_{\{\texttt{erStatus} = "negative"\}}.\]

\noindent\textbf{GBSG}

As for the METABRIC data, the probability of missing values in nodes increases with the number of positive lymph nodes:
\[b_{i\ \texttt{nodes}} = -1 + 0.3 \cdot\texttt{nodes}.\]

With an increasing pgr, the probability of a missing value in this variable decreases:
\[b_{i\ \texttt{pgr}} = 3 - 0.1 \cdot\texttt{pgr}.\]

\newpage

\subsection{Formulas for the Evaluation Metrics}\label{app:formulas}

\noindent\textbf{C-Index}

Harrell et al. \cite{HARRELL1996} define the Concordance index as the proportion of concordant pairs (according to the predicted risk) among all applicable pairs (where a comparison is possible). A pair of observations $(i,j)$ is concordant if the risk of observation $i$ is larger than that of observation $j$, and the survival time of observation $i$ is lower than for observation $j$.

\noindent\textbf{Integrated Brier Score}

For the calculation of the Integrated Brier Score, we used an IPCW version of the Brier Score \cite{Graf1999, Gerds2006}. Due to stability, we chose to define a maximum value $\tau$ based on the estimated censoring function $\hat{G}$:

\[\tau \coloneqq \max\{t_i: t_i \in \mathcal{T}, \hat{G}(t_i) \geq 0.1\},\]

where $\mathcal{T} \subseteq \{t_1,\dots,t_n\}$ are the observations with an observed event.
For a specific timepoint $0 \leq y \leq \tau$, the estimated brier score can be written as:
\[
\widehat{BS}(y) = \frac{1}{n} \sum_{i=1}^n\left[\cfrac{\hat{S}(y|x_i)^2\cdot\mathbbm{1}(t_i\leq y, \delta_i = 1)}{\hat{G}(t_i)} + \cfrac{(1-\hat{S}(y|x_i))^2\cdot \mathbbm{1}(t_i > y)}{\hat{G}(y)}\right],
\]
where $t_i$ is the observed time and $\delta_i$ the observed indicator of observation $i$.
The integrated brier score up to time $\tau$ is then defined as
\[
\widehat{IBS} = \cfrac{1}{|\mathcal{T^{\ast}}|}\sum_{t \in \mathcal{T}^{\ast}} \widehat{BS}(t),
\]
with $\mathcal{T^{\ast}}\coloneqq \{t\in \mathcal{T}: t\leq \tau\}$. The IPCW weights were truncated at the 99th percentile.

\newpage
\subsection{Complete Case Analysis} \label{app:cca}

\begin{figure}[h]
    \centering
    \includegraphics[width = .8\textwidth]{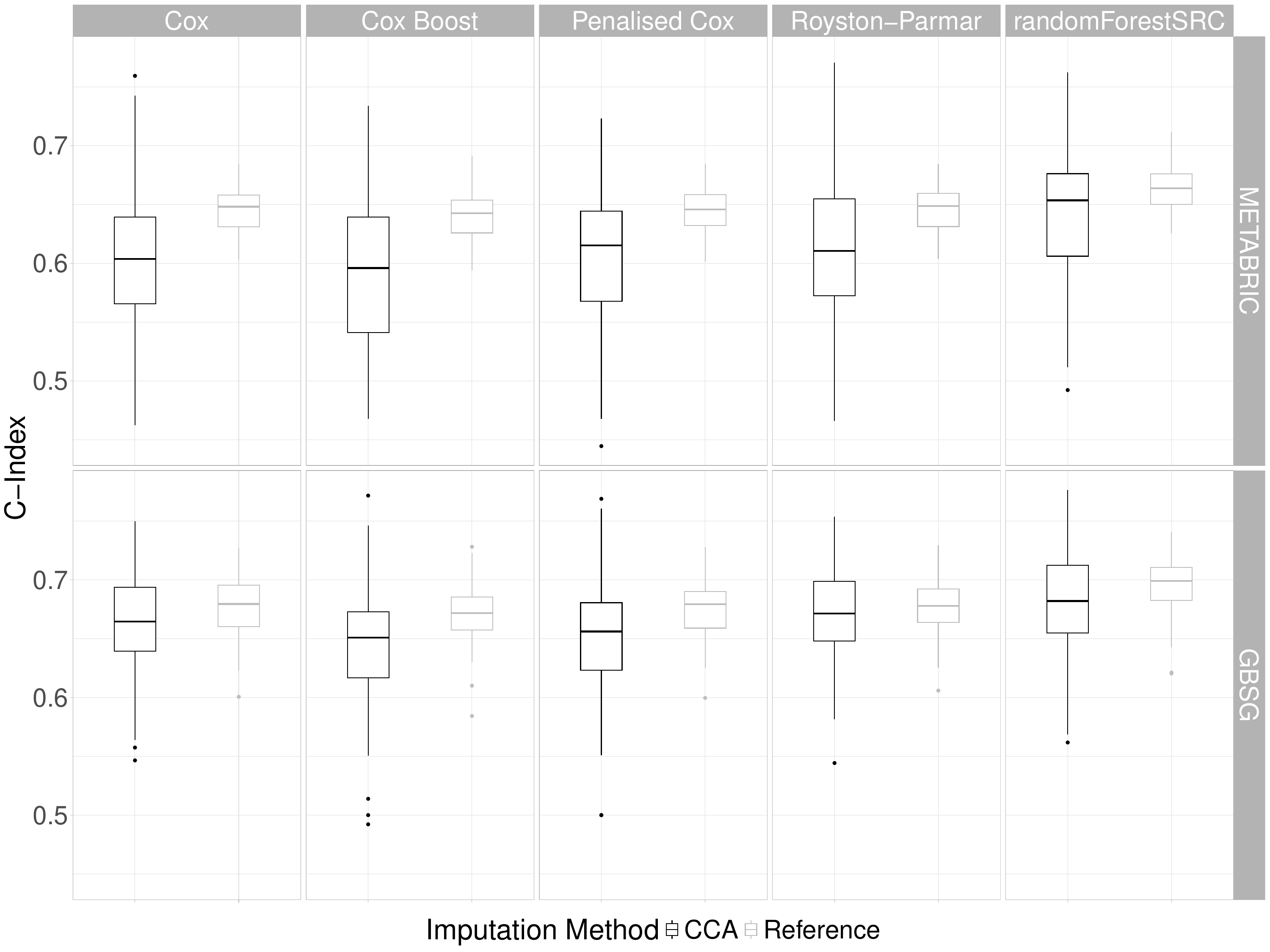}
    \caption{Boxplots of the \textbf{C-index} of the model prediction for the GBSG dataset under different missing rates, and survival models.}
    \label{fig:cca_c_ind_gbsg_full}
\end{figure}

In different applications, complete case analysis (CCA) is often used when missing values occur during data collection. A problem here is that the results may be biased if the missingness is not MCAR. In Figure \ref{fig:cca_c_ind_gbsg_full}, the results for the C-Index are shown for 10\,\% missing values and the MAR mechanism. The reference is the model that is trained and applied on the dataset without missing values. Since there were too many missing values for the CCA for 30\,\% and 50\,\% missing values, the results are not shown here. The C-Index is an example. The results are similar for the other measures.

It can be seen that the variability of the results is much higher when the CCA is applied (compared to the reference) and that in median the C-Index is lower for the CCA compared to the reference. In addition, for the Cox Model, the whisker of the Boxplots almost go from the lowest to the highest value of the range of the C-Index. This is similar for the other survival models for both datasets.

\begin{figure}[h]
    \centering
    \includegraphics[width = .9\textwidth]{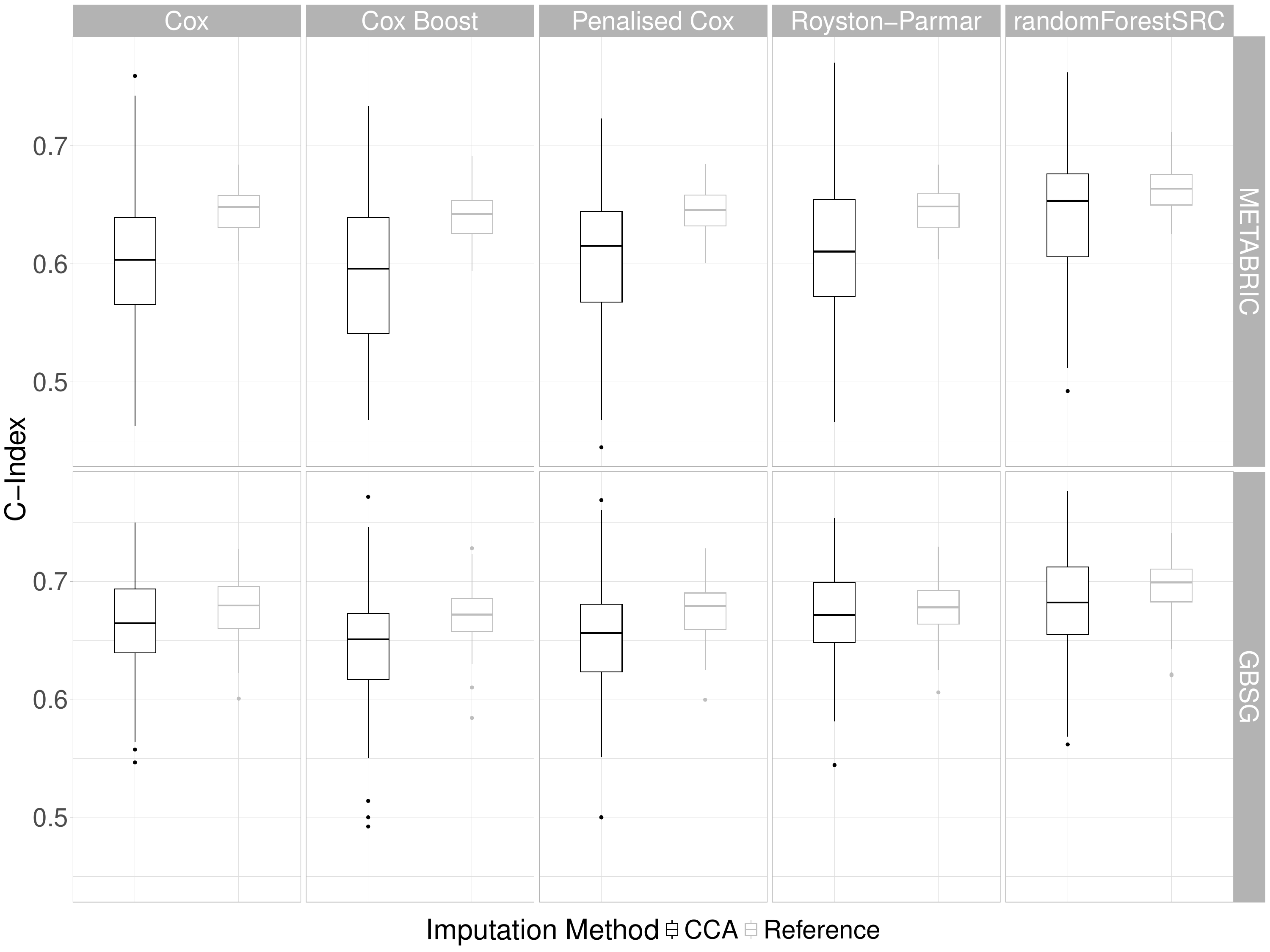}
    \caption{Boxplots of the \textbf{C-index} of the model prediction for patients up to the age of 50 from the GBSG dataset under different missing rates, and survival models.}
    \label{fig:cca_c_ind_gbsg_full_young}
\end{figure}

For the younger patients (up to the age of 50 years), the same is shown in Figure \ref{fig:cca_c_ind_gbsg_full_young}. The results are similar to the results for the full dataset. Overall, using the CCA to handle missing values, does not seem to be suitable for the considered datasets.

\newpage

\subsection{Full Results for the METABRIC results}\label{app:plots}

\subsubsection{Results for the Full Dataset}

\noindent\textbf{C-Index for the METABRIC data}

\begin{figure}[h]
    \centering
    \includegraphics[width = .9\textwidth]{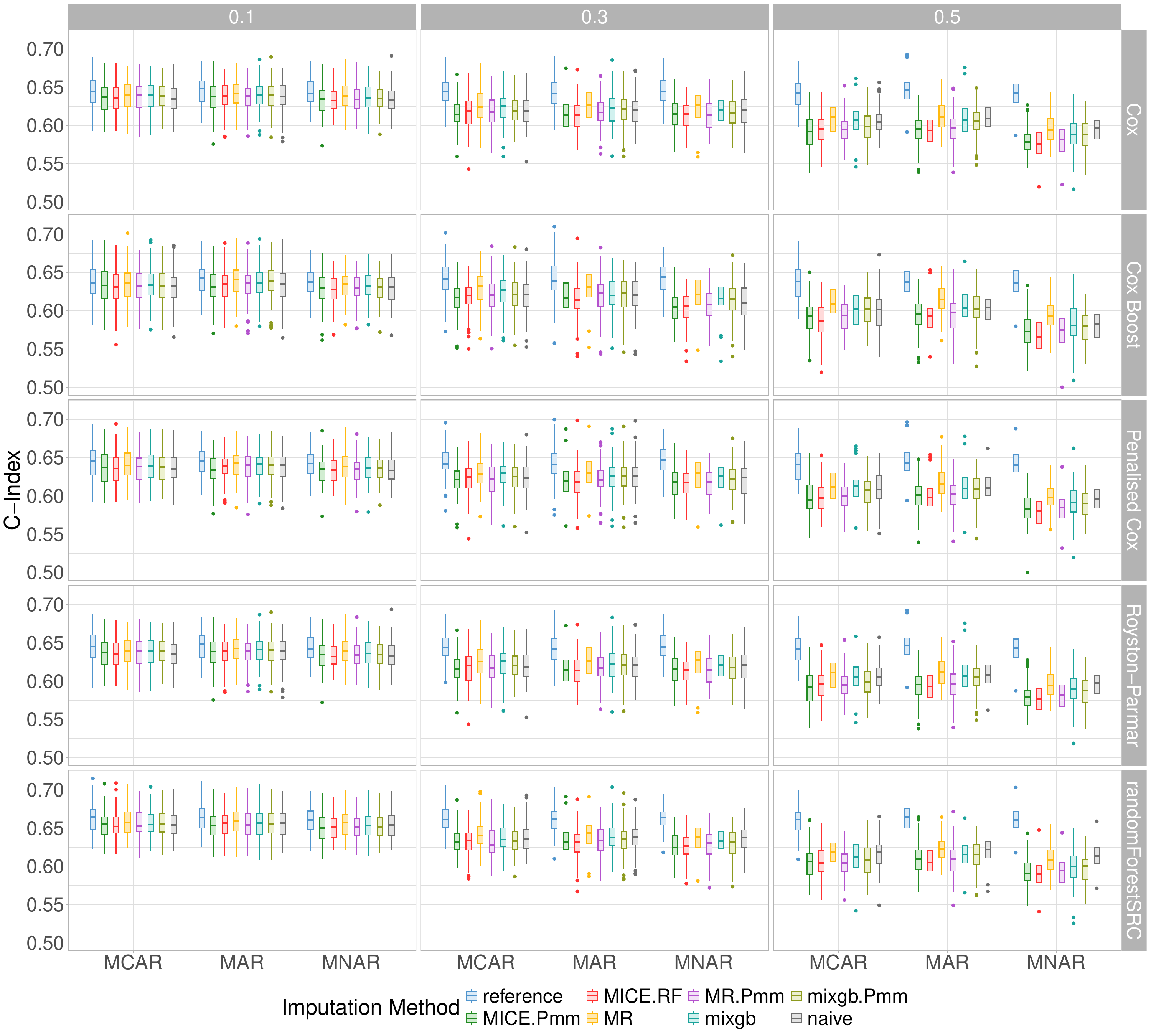}
    \caption{Boxplots of the estimated \textbf{C-index} on the test sets for METABRIC across different missing rates stratified by imputation and survival models and missing rate.}
    \label{fig:c_ind_metabric_full}
\end{figure}

\begin{table}[H]
\centering
\caption{Summary of C-Index for METABRIC dataset by missingness mechanism. Ratio of the MAR values to the MNAR values.} 
\label{tab:metabric_cindex}
\begin{tabular}{cccccc}
  \hline
Survival Model & Imputation Method & mean & median & sd & IQR \\ 
  \hline
Cox & MICE.Pmm & 1.023 & 1.021 & 1.054 & 1.162 \\ 
   & MICE.RF & 1.008 & 1.013 & 1.015 & 1.185 \\ 
   & MR & 1.005 & 1.006 & 1.015 & 0.719 \\ 
   & MR.Pmm & 1.005 & 1.002 & 1.208 & 1.076 \\ 
   & mixgb & 1.008 & 1.002 & 0.963 & 0.752 \\ 
   & mixgb.Pmm & 1.003 & 1.001 & 1.030 & 1.155 \\ 
   & naive & 1.007 & 1.007 & 1.131 & 0.956 \\ \hline
  CoxBoost & MICE.Pmm & {1.017} & 1.014 & 1.179 & 0.955 \\ 
   & MICE.RF & {1.017} & 1.016 & 0.970 & 0.899 \\ 
   & MR & 1.003 & 1.005 & 1.015 & 1.106 \\ 
   & MR.Pmm & 1.006 & 1.000 & 1.003 & 0.857 \\ 
   & mixgb & 1.002 & 0.998 & 0.985 & 0.963 \\ 
   & mixgb.Pmm & 1.005 & 1.006 & 1.040 & 0.960 \\ 
   & naive & 1.010 & 1.005 & 1.021 & 1.082 \\ \hline
  Penalised Cox & MICE.Pmm & {1.013} & 1.015 & 0.976 & 0.930 \\ 
   & MICE.RF & 1.002 & 0.998 & 0.983 & 1.014 \\ 
   & MR & 1.005 & 1.007 & 1.037 & 0.923 \\ 
   & MR.Pmm & 1.007 & 1.004 & 1.014 & 0.721 \\ 
   & mixgb & 1.002 & 1.000 & 1.105 & 1.218 \\ 
   & mixgb.Pmm & 1.002 & 1.000 & 0.938 & 0.836 \\ 
   & naive & 1.008 & 1.007 & 1.079 & 1.015 \\ \hline
  Royston-Parmar & MICE.Pmm & {1.021} & 1.023 & 1.063 & 1.007 \\ 
   & MICE.RF & 1.002 & 0.998 & 1.116 & 1.081 \\ 
   & MR & 1.002 & 0.999 & 0.930 & 0.858 \\ 
   & MR.Pmm & 1.003 & 1.000 & 1.030 & 0.922 \\ 
   & mixgb & 1.005 & 0.998 & 0.986 & 1.186 \\ 
   & mixgb.Pmm & 1.010 & 1.012 & 1.013 & 0.884 \\ 
   & naive & 1.008 & 1.006 & 1.074 & 0.827 \\ \hline
  Random Survival Forest & MICE.Pmm & 1.007 & 1.007 & 0.990 & 1.278 \\ 
  & MICE.RF & 1.005 & 0.999 & 0.962 & 1.125 \\ 
   & MR & 1.008 & 1.002 & 1.018 & 0.926 \\ 
   & MR.Pmm & 1.006 & 1.006 & 1.015 & 0.963 \\ 
   & mixgb & 1.005 & 1.004 & 1.019 & 0.773 \\ 
  & mixgb.Pmm & 1.007 & 1.008 & 1.113 & 1.066 \\ 
   & naive & 1.004 & 1.001 & 1.057 & 0.877 \\ 
   \hline
\end{tabular}

\end{table}

\newpage
\noindent\textbf{Brier Score at three years for the METABRIC data}

\begin{figure}[h]
    \centering
    \includegraphics[width = .9\textwidth]{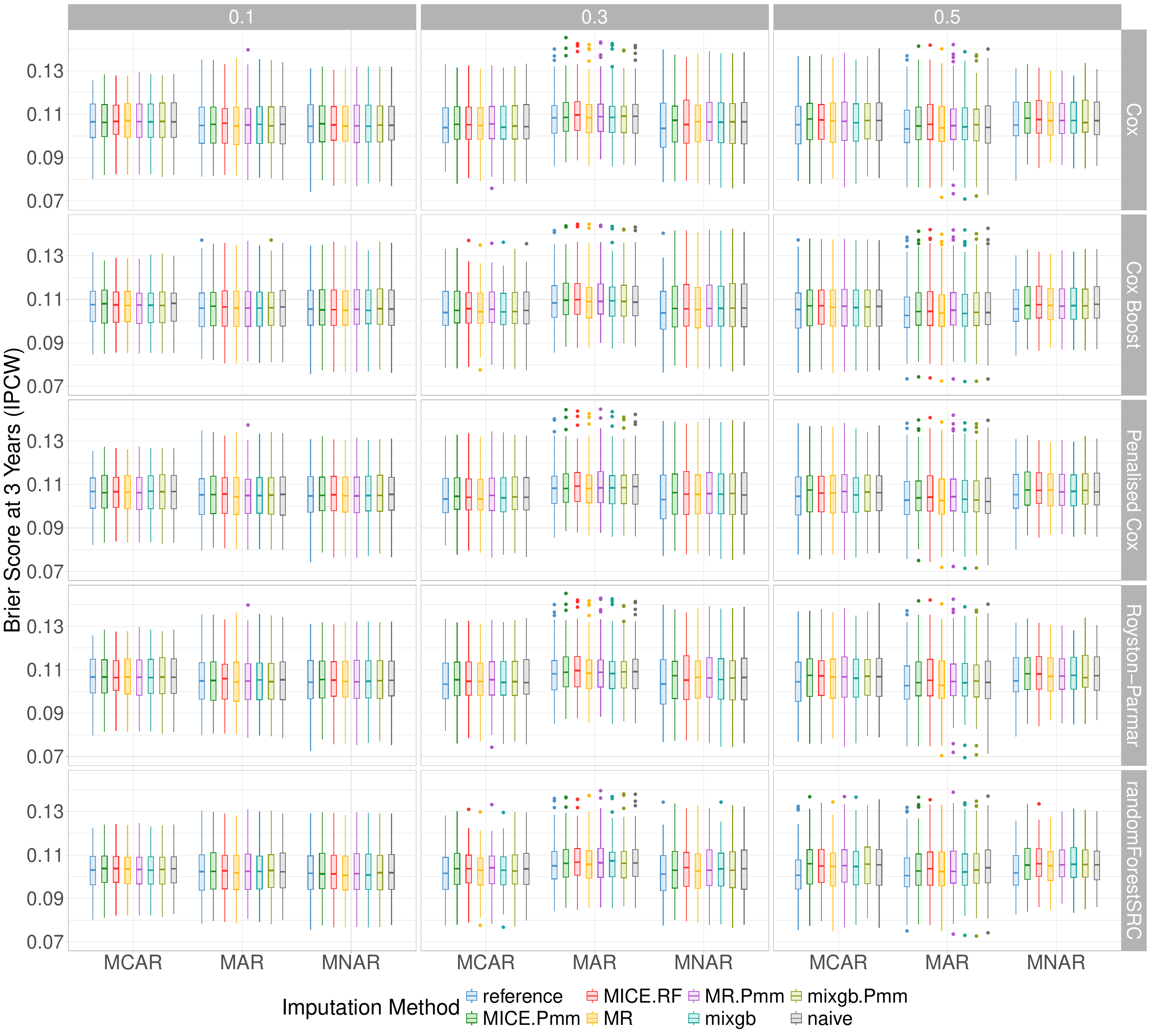}
    \caption{Boxplots of the estimated \textbf{Brier Score at three years} on the test sets for METABRIC across different missing rates stratified by imputation and survival models and missing rate.}
    \label{fig:3ysurv_metabric_full}
\end{figure}

\begin{table}[H]
\centering
\caption{Summary of Brier Score at three years for METABRIC dataset by missingness mechanism. Ratio of the MAR values to the MNAR values.} 
\label{tab:metabric_brier}
\begin{tabular}{cccccc}
  \hline
Survival Model & Imputation Method & mean & median & sd & IQR \\ 
  \hline
Cox & MICE.Pmm & 1.037 & 1.036 & 0.926 & 0.777 \\ 
   & MICE.RF & 1.035 & 1.029 & 0.909 & 0.720 \\ 
   & MR & 1.036 & 1.023 & 0.915 & 0.715 \\ 
   & MR.Pmm & 1.038 & 1.035 & 0.910 & 0.674 \\ 
   & mixgb & 1.033 & 1.037 & 0.902 & 0.709 \\ 
   & mixgb.Pmm & 1.034 & 1.026 & 0.901 & 0.664 \\ 
   & naive & 1.035 & 1.030 & 0.911 & 0.802 \\ \hline
  CoxBoost & MICE.Pmm & 1.036 & 1.041 & 0.929 & 0.731 \\ 
   & MICE.RF & 1.033 & 1.026 & 0.913 & 0.688 \\ 
   & MR & 1.032 & 1.021 & 0.911 & 0.659 \\ 
   & MR.Pmm & 1.032 & 1.026 & 0.910 & 0.712 \\ 
   & mixgb & 1.038 & 1.015 & 0.895 & 0.799 \\ 
   & mixgb.Pmm & 1.035 & 1.027 & 0.890 & 0.679 \\ 
   & naive & 1.033 & 1.034 & 0.911 & 0.816 \\ \hline
  Penalised Cox & MICE.Pmm & 1.033 & 1.035 & 0.936 & 0.753 \\ 
   & MICE.RF & 1.037 & 1.013 & 0.898 & 0.808 \\ 
   & MR & 1.034 & 1.025 & 0.895 & 0.661 \\ 
   & MR.Pmm & 1.038 & 1.025 & 0.913 & 0.762 \\ 
   & mixgb & 1.039 & 1.042 & 0.905 & 0.686 \\ 
   & mixgb.Pmm & 1.035 & 1.025 & 0.899 & 0.715 \\ 
   & naive & 1.034 & 1.036 & 0.889 & 0.749 \\ \hline
  Royston-Parmar & MICE.Pmm & 1.038 & 1.031 & 0.930 & 0.731 \\ 
   & MICE.RF & 1.037 & 1.042 & 0.908 & 0.672 \\ 
   & MR & 1.034 & 1.024 & 0.902 & 0.688 \\ 
   & MR.Pmm & 1.034 & 1.028 & 0.909 & 0.710 \\ 
   & mixgb & 1.033 & 1.018 & 0.900 & 0.762 \\ 
   & mixgb.Pmm & 1.036 & 1.031 & 0.880 & 0.755 \\ 
   & naive & 1.033 & 1.031 & 0.872 & 0.732 \\ \hline
  Random Survival Forest & MICE.Pmm & 1.034 & 1.033 & 0.934 & 0.732 \\ 
   & MICE.RF & 1.031 & 1.017 & 0.912 & 0.773 \\ 
   & MR & 1.036 & 1.019 & 0.907 & 0.712 \\ 
   & MR.Pmm & 1.033 & 1.026 & 0.882 & 0.696 \\ 
   & mixgb & 1.037 & 1.025 & 0.910 & 0.687 \\ 
   & mixgb.Pmm & 1.033 & 1.024 & 0.923 & 0.786 \\ 
   & naive & 1.036 & 1.026 & 0.883 & 0.684 \\ 
   \hline
\end{tabular}
\end{table}

\newpage
\noindent\textbf{Brier Score for the METABRIC data}
\begin{figure}[h]
    \centering
    \includegraphics[width = .9\textwidth]{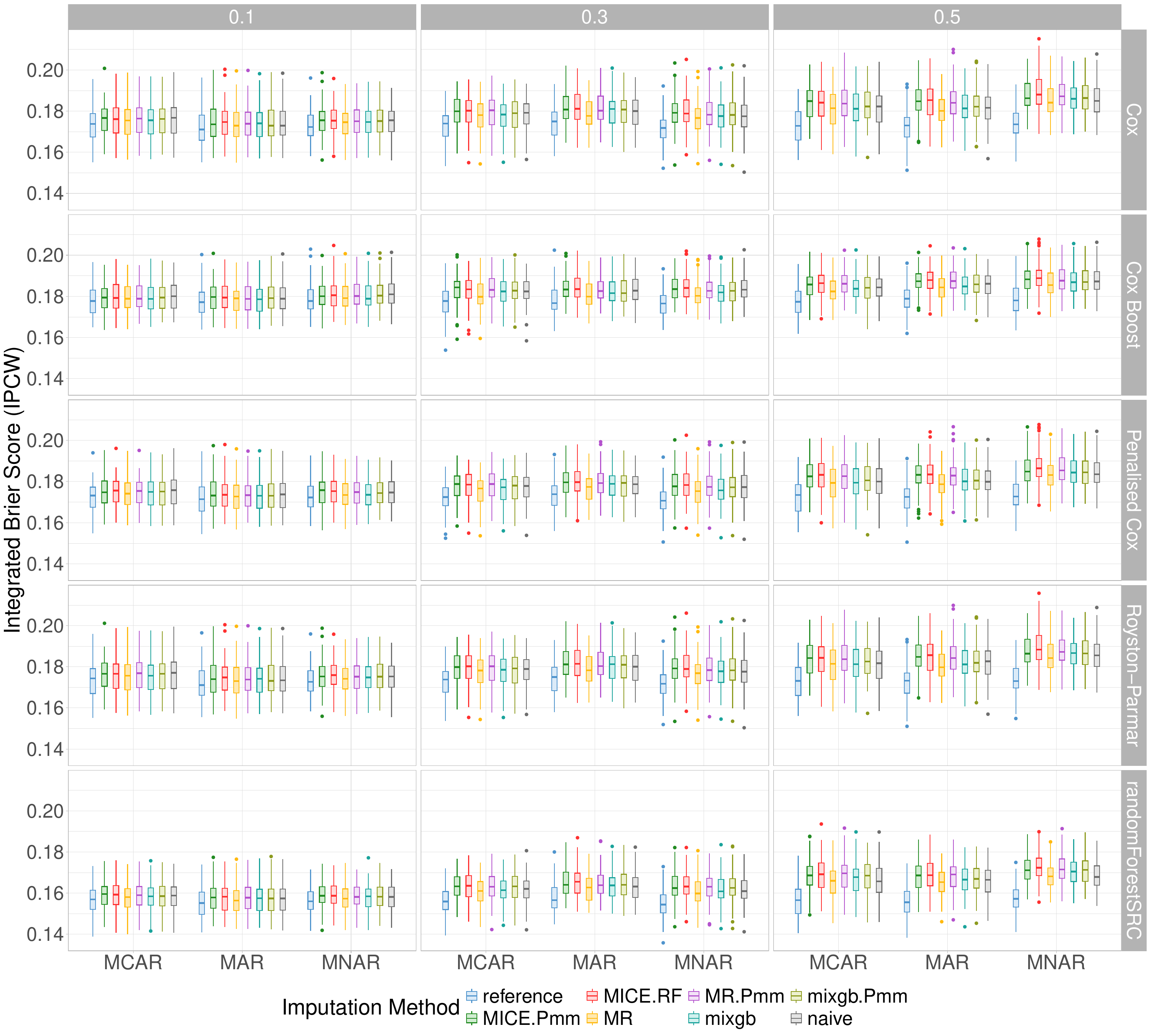}
    \caption{Boxplots of the estimated \textbf{Brier Score} on the test sets for METABRIC across different missing mechanisms stratified by imputation and survival models and missing rate.}
    \label{fig:brier_metabric_full}
\end{figure}

\newpage
\subsubsection{Results for the Younger Patients}

\begin{table}[H]
\centering
\caption{Characteristics of the patients younger up to the age of 50 from the METABRIC dataset.}
\label{tab:patient_char_metabric_young}
\begin{tabular}{lrr}
\toprule\toprule
\textbf{Characteristic} & \textbf{$n$ (\%)} & \textbf{Median [IQR]} \\
\midrule
Patients, total & 250&\\
\addlinespace
\textit{Demographics} & &\\
Age at diagnosis (years) & &43.65 [7.51]\\
\addlinespace
\textit{Tumor} & &\\
Tumor size (mm) & &21.5 [14]\\
Tumor stage & &\\
\quad Stage I & 90 (36.00\,\%)&\\
\quad Stage II & 139 (55.60\,\%)&\\
\quad Stage III+ & 21 (8.40\,\%)&\\
Histologic grade & &\\
\quad Grade 1 & 19 (7.60\,\%)&\\
\quad Grade 2 & 81 (32.40\,\%)&\\
\quad Grade 3 & 150 (60.00\,\%) &\\
ER positive & 158 (63.20\,\%)&\\
HER2 positive & 48 (19.20\,\%)&\\
\addlinespace
\textit{Treatment} & &\\
Chemotherapy & 173 (69.20\,\%) &\\
Hormone therapy & 89 (35.6\,\%) &\\
\addlinespace
\textit{Outcome} & &\\
Events& 125 (50.00\,\%)&\\
Recurrence-free survival (months) & & 118.77 [137.58]\\
\bottomrule\bottomrule
\end{tabular}
\end{table}

\newpage
\noindent\textbf{C-Index for the younger patients of the METABRIC data}
\begin{figure}[H]
    \centering
    \includegraphics[width = .9\textwidth]{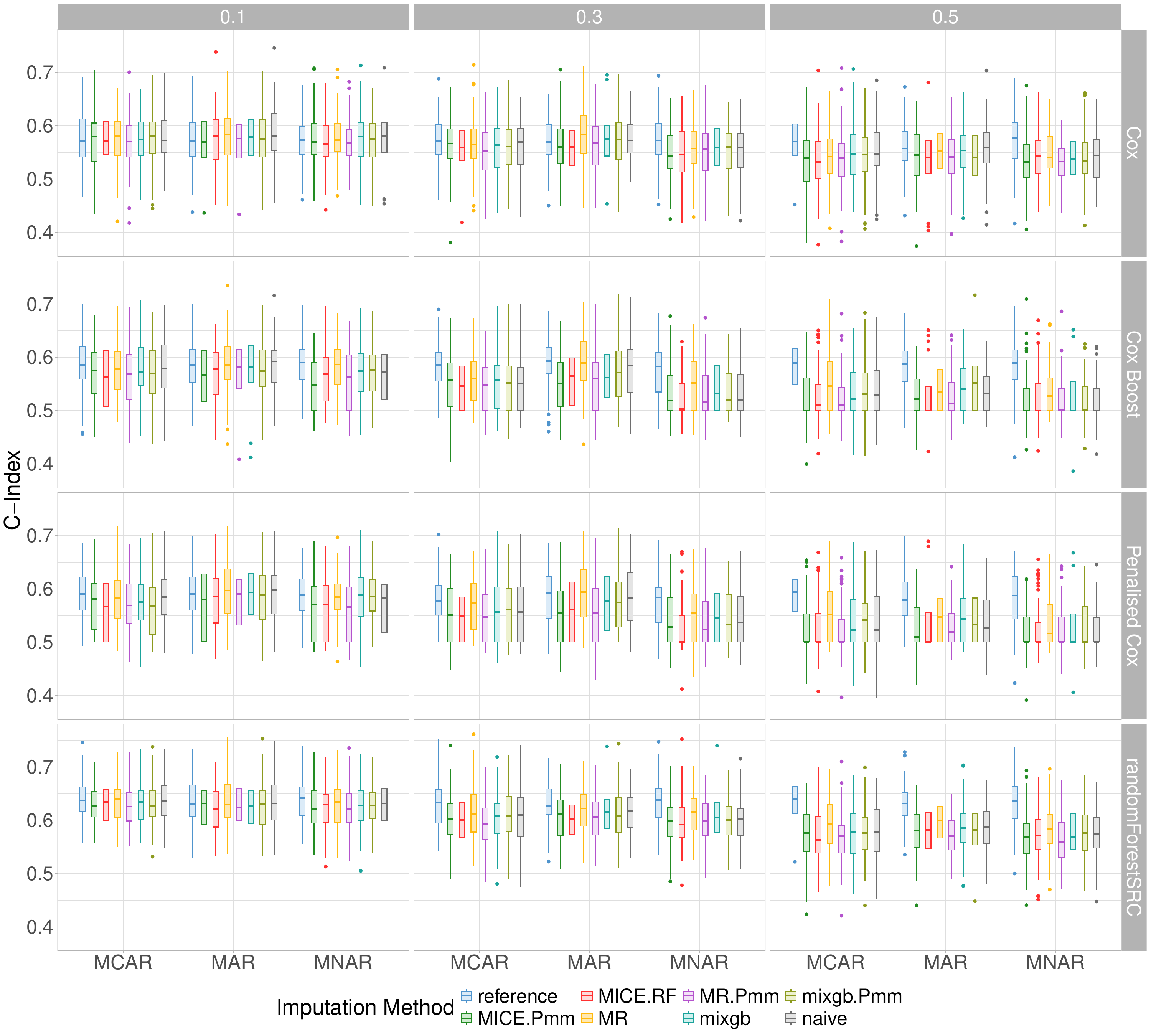}
    \caption{Boxplots of the estimated \textbf{C-Index} on the test sets for patients up to the age of 50 from the METABRIC dataset under different missing mechanisms stratified by imputation and survival models and missing rate.}
    \label{fig:c_ind_metabric_full_young}
\end{figure}

\newpage
\begin{table}[H]
\centering
\caption{Summary of C-Index for the younger patients of the METABRIC dataset by missingness mechanism. Ratio of the MAR values to the MNAR values. $\ast:$ The models that converged are included.} 
\label{tab:metabric_cindex_young}
\begin{tabular}{cccccc}
  \hline
Survival Model & Imputation Method & mean & median & sd & IQR \\ 
  \hline
Cox & MICE.Pmm & 1.034 & 1.063 & 0.950 & 1.268 \\ 
   & MICE.RF & 1.070 & 1.098 & 1.288 & 1.208 \\ 
   & MR & 1.014 & 1.020 & 1.001 & 1.053 \\ 
   & MR.Pmm & 1.061 & 1.122 & 1.311 & 2.266 \\ 
   & mixgb & 1.068 & 1.087 & 1.155 & 1.056 \\ 
   & mixgb.Pmm & 1.048 & 1.073 & 1.465 & 0.454 \\ 
   & naive & 1.013 & 1.011 & 0.967 & 1.019 \\ \hline
  CoxBoost & MICE.Pmm & 1.072 & 1.123 & 1.396 & 1.735 \\ 
    & MICE.RF & 1.082 & 1.125 & 1.205 & 1.206 \\ 
    & MR & 1.030 & 1.028 & 0.838 & 0.835 \\ 
    & MR.Pmm & 1.069 & 1.073 & 1.082 & 0.993 \\ 
    & mixgb & 1.034 & 1.037 & 1.228 & 1.250 \\ 
    & mixgb.Pmm & 1.043 & 1.051 & 1.167 & 1.109 \\ 
    & naive & 1.012 & 1.012 & 1.019 & 1.022 \\ \hline
  Penalised Cox & MICE.Pmm & 1.066 & 1.068 & 1.105 & 0.790 \\ 
    & MICE.RF & 1.033 & 1.029 & 1.014 & 1.026 \\ 
    & MR & 1.034 & 1.025 & 1.099 & 1.050 \\ 
    & MR.Pmm & 1.030 & 1.060 & 1.159 & 1.325 \\ 
    & mixgb & 0.991 & 0.975 & 0.689 & 0.472 \\ 
    & mixgb.Pmm & 1.058 & 1.046 & 0.564 & 0.682 \\ 
    & naive & 1.018 & 1.018 & 0.926 & 0.982 \\ \hline
  Royston-Parmar$\ast$ & MICE.Pmm & 1.042 & 1.087 & 1.079 & 1.389 \\ 
   & MICE.RF & 1.021 & 1.026 & 0.856 & 0.855 \\ 
   & MR & 1.042 & 1.024 & 0.775 & 0.828 \\ 
   & MR.Pmm & 1.045 & 1.058 & 1.085 & 1.104 \\ 
   & mixgb & 1.034 & 1.056 & 1.285 & 3.683 \\ 
   & mixgb.Pmm & 1.019 & 1.022 & 1.007 & 1.236 \\ 
   & naive & 1.018 & 1.011 & 1.151 & 1.217 \\ \hline
  Random Survival Forest & MICE.Pmm & 1.036 & 1.056 & 1.082 & 0.971 \\ 
   & MICE.RF & 1.041 & 1.046 & 1.048 & 1.176 \\ 
   & MR & 1.029 & 1.051 & 1.029 & 1.148 \\ 
   & MR.Pmm & 1.049 & 1.078 & 1.110 & 0.944 \\ 
   & mixgb & 0.975 & 0.985 & 1.158 & 1.477 \\ 
   & mixgb.Pmm & 1.009 & 1.018 & 0.906 & 0.964 \\ 
   & naive & 1.027 & 1.028 & 1.029 & 1.098 \\ 
   \hline
\end{tabular}
\end{table}

\newpage
\noindent\textbf{Brier Score at three Years for the younger patients of the METABRIC data}
\begin{figure}[H]
    \centering
    \includegraphics[width = .9\textwidth]{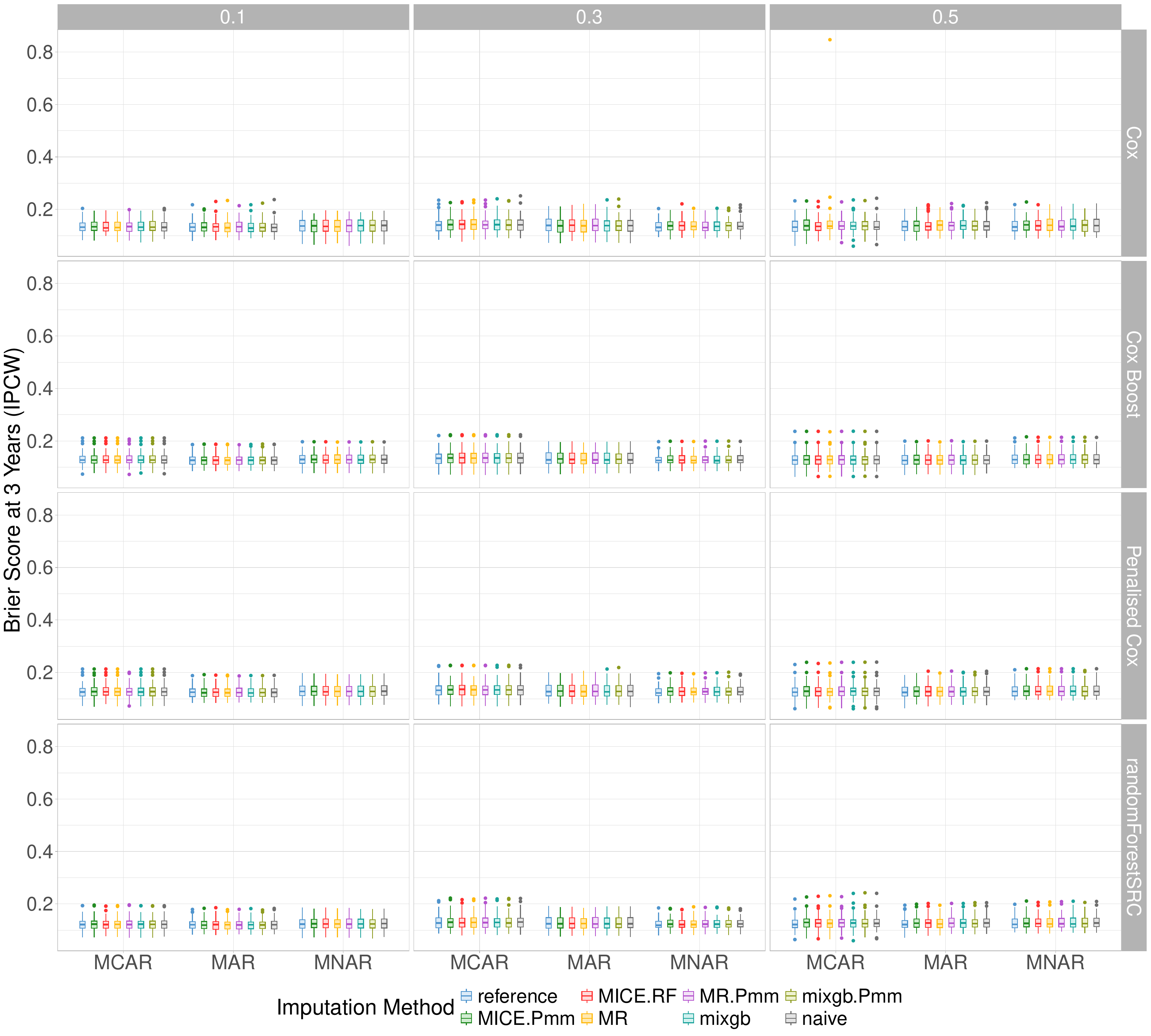}
    \caption{Boxplots of the estimated \textbf{Brier Score at three years} on the test sets for patients up to the age of 50 from the METABRIC dataset under different missing mechanisms stratified by imputation and survival models and missing rate.}
    \label{fig:3ysurv_metabric_full_young}
\end{figure}

\newpage

\begin{table}[H]
\centering
\caption{Summary of Brier Score at three years for the younger patients of the METABRIC dataset by missingness mechanism. Ratio of the MAR values to the MNAR values. $\ast:$ The models that converged are included.} 
\label{tab:metabric_brier_young}
\begin{tabular}{cccccc}
  \hline
Survival Model & Imputation Method & mean & median & sd & IQR \\ 
  \hline
Cox & MICE.Pmm & 1.026 & 1.030 & 1.253 & 1.403 \\ 
   & MICE.RF & 1.025 & 1.025 & 1.263 & 1.518 \\ 
   & MR & 1.032 & 1.061 & 1.325 & 1.349 \\ 
   & MR.Pmm & 1.011 & 1.006 & 1.267 & 1.385 \\ 
   & mixgb & 1.007 & 1.011 & 1.301 & 1.425 \\ 
   & mixgb.Pmm & 1.105 & 1.035 & 0.796 & 0.880 \\ 
   & naive & 1.016 & 1.030 & 1.282 & 1.436 \\ \hline
  CoxBoost & MICE.Pmm & 1.024 & 1.016 & 1.256 & 1.400 \\ 
   & MICE.RF & 1.023 & 1.008 & 1.277 & 1.430 \\ 
   & MR & 1.010 & 1.020 & 1.196 & 1.161 \\ 
   & MR.Pmm & 1.009 & 1.009 & 1.363 & 1.588 \\ 
   & mixgb & 0.995 & 1.035 & 1.332 & 1.730 \\ 
   & mixgb.Pmm & 0.971 & 0.983 & 1.086 & 1.716 \\ 
   & naive & 1.021 & 1.007 & 1.286 & 1.541 \\ \hline
  Penalised Cox & MICE.Pmm & 1.023 & 1.012 & 1.278 & 1.614 \\ 
   & MICE.RF & 1.003 & 1.002 & 1.308 & 1.451 \\ 
   & MR & 1.002 & 0.988 & 1.223 & 1.203 \\ 
   & MR.Pmm & 1.022 & 1.005 & 1.298 & 1.873 \\ 
   & mixgb & 1.111 & 1.201 & 1.526 & 4.290 \\ 
   & mixgb.Pmm & 1.055 & 1.065 & 1.479 & 2.131 \\ 
   & naive & 1.015 & 1.013 & 1.277 & 1.463 \\ \hline
  Royston-Parmar$\ast$ & MICE.Pmm & 1.026 & 1.008 & 1.239 & 1.719 \\ 
   & MICE.RF & 1.006 & 1.010 & 1.141 & 1.357 \\ 
   & MR & 1.002 & 1.024 & 1.312 & 1.519 \\ 
   & MR.Pmm & 1.017 & 1.002 & 1.312 & 1.185 \\ 
   & mixgb & 1.064 & 1.100 & 0.613 & 0.665 \\ 
   & mixgb.Pmm & 1.020 & 1.013 & 1.300 & 1.514 \\ 
   & naive & 1.013 & 1.010 & 1.312 & 1.522 \\ \hline
  Random Survival Forest & MICE.Pmm & 1.031 & 1.023 & 1.268 & 1.466 \\ 
   & MICE.RF & 0.992 & 1.016 & 1.338 & 1.437 \\ 
   & MR & 1.020 & 1.015 & 1.279 & 1.403 \\ 
   & MR.Pmm & 1.017 & 1.008 & 1.333 & 1.490 \\ 
   & mixgb & 1.048 & 1.070 & 1.032 & 1.419 \\ 
   & mixgb.Pmm & 1.012 & 1.032 & 1.277 & 1.497 \\ 
   & naive & 1.011 & 1.006 & 1.343 & 1.605 \\ 
   \hline
\end{tabular}
\end{table}

\newpage
\noindent\textbf{Brier Score for the younger patients of the METABRIC data}
\begin{figure}[H]
    \centering
    \includegraphics[width = .9\textwidth]{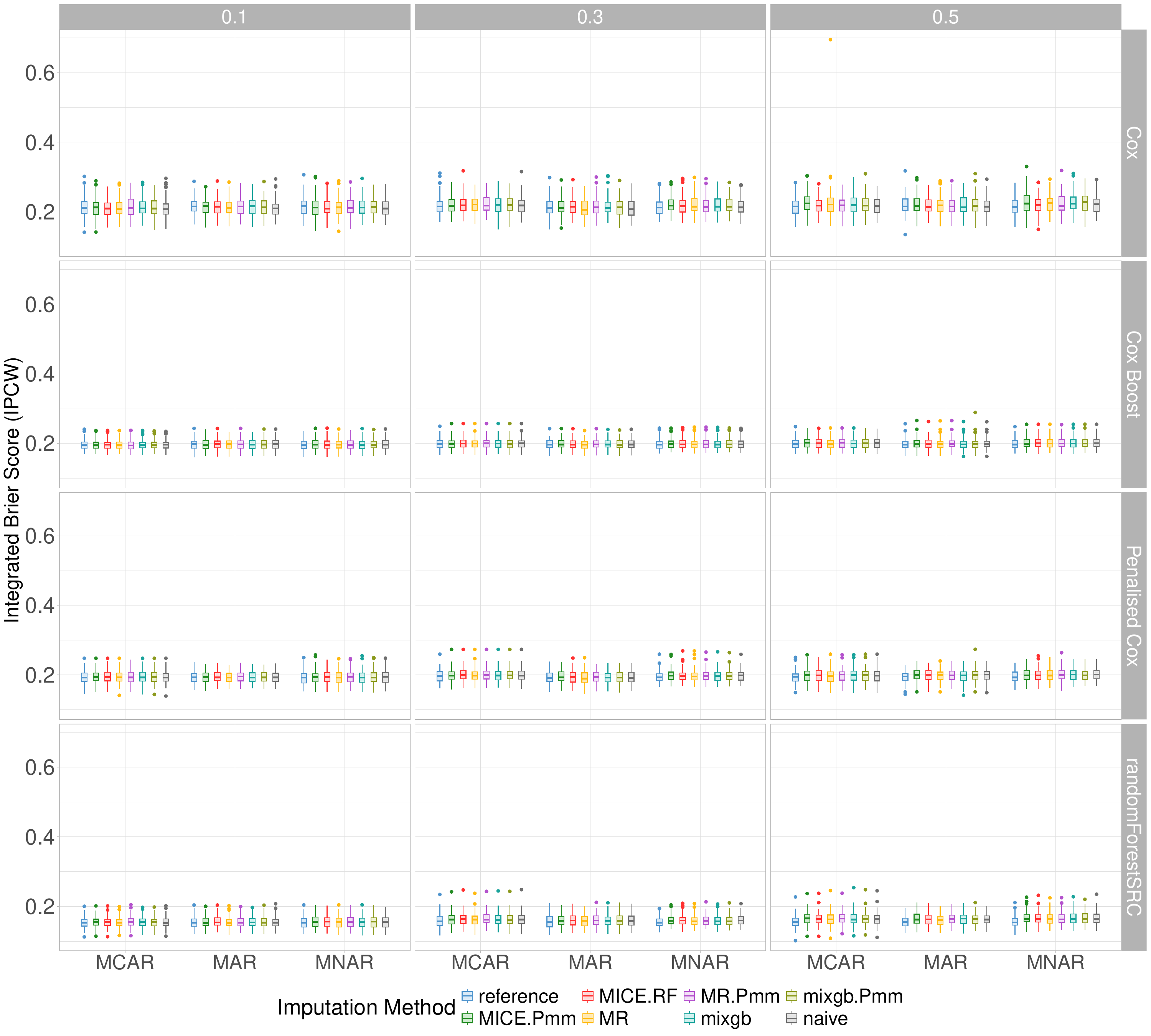}
    \caption{Boxplots of the estimated \textbf{Brier Score} on the test sets for patients up to the age of 50 from the METABRIC dataset under different missing mechanisms stratified by imputation and survival models and missing rate.}
    \label{fig:brier_metabric_full_young}
\end{figure}

\newpage
\subsection{Evaluation for the GBSG Dataset}\label{app:GBSG}

\subsubsection{Patient Characteristics}

\begin{table}[h]
\centering
\caption{Characteristics of the patients from the GBSG dataset}
\label{tab:patient_char_gbsg}
\begin{tabular}{lrr}
\toprule\toprule
\textbf{Characteristic} & \textbf{$n$ (\%)} & \textbf{Median [IQR]} \\
\midrule
Patients, total & 686&\\
\addlinespace
\textit{Demographics} & &\\
Age at diagnosis (years) & &53 [15]\\
\quad $\leq50$ & 289 (42.13\,\%)&\\
\quad $> 50$ & 397 (57.87\,\%)&\\
\addlinespace
\textit{Tumor} & &\\
Tumor size (mm) & &25 [15]\\
Histologic grade & &\\
\quad Grade 1 & 81 (11.81\,\%)&\\
\quad Grade 2 & 444 (64.72\,\%)&\\
\quad Grade 3 & 161 (23.47\,\%) &\\
Estrogen receptors (fmol/l) & &36 [106]\\
Progesterone receptors (fmol/l) & &32.5 [124.75]\\
\addlinespace
\textit{Treatment} & &\\
Hormone therapy & 246 (35.86\,\%) &\\
\addlinespace
\textit{Outcome} & &\\
Events& 299 (43.59\,\%)&\\
Recurrence-free survival (days) & & 1084 [1117]\\
\bottomrule\bottomrule
\end{tabular}
\end{table}

\begin{table}[h]
\centering
\caption{Characteristics of the patients up to the age of 50 from the GBSG dataset}
\label{tab:patient_char_gbsg_young}
\begin{tabular}{lrr}
\toprule\toprule
\textbf{Characteristic} & \textbf{$n$ (\%)} & \textbf{Median [IQR]} \\
\midrule
Patients, total & 289&\\
\addlinespace
\textit{Demographics} & &\\
Age at diagnosis (years) & &45 [7]\\
\addlinespace
\textit{Tumor} & &\\
Tumor size (mm) & &27 [15]\\
Histologic grade & &\\
\quad Grade 1 & 38 (13.15\,\%)&\\
\quad Grade 2 & 179 (61.94\,\%)&\\
\quad Grade 3 & 72 (24.91\,\%) &\\
Estrogen receptors (fmol/l) & &26 [63]\\
Progesterone receptors (fmol/l) & &33 [131]\\
\addlinespace
\textit{Treatment} & &\\
Hormone therapy & 226 (78.20\,\%) &\\
\addlinespace
\textit{Outcome} & &\\
Events& 114 (39.45\,\%)&\\
Recurrence-free survival (days) & & 1093 [1175]\\
\bottomrule\bottomrule
\end{tabular}
\end{table}

\newpage

\subsubsection{Results for the Full Dataset}

\noindent\textbf{C-Index for the GBSG data}

\begin{figure}[H]
    \centering
    \includegraphics[width = .9\textwidth]{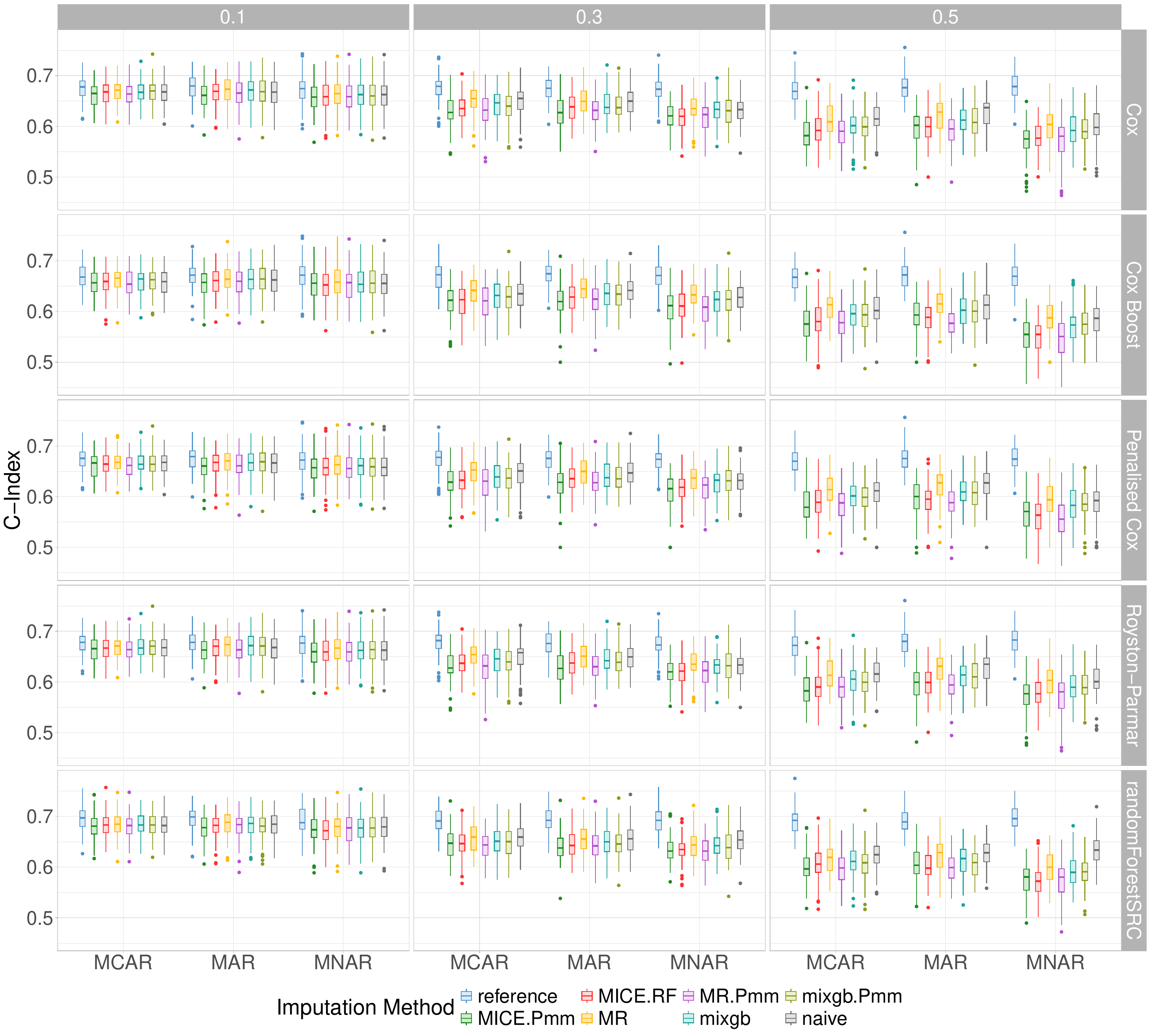}
    \caption{Boxplots of the estimated \textbf{C-index} on the test sets for GBSG across different missing rates stratified by imputation and survival models and missing rate.}
    \label{fig:c_ind_gbsg}
\end{figure}

\newpage
\begin{table}[H]
\centering
\caption{Summary of C-Index for GBSG dataset by missingness mechanism. Ratio of the MAR values to the MNAR values. $\ast:$ The models that converged are included.} 
\label{tab:gbsg_cindex}
\begin{tabular}{cccccc}
  \hline
Survival Model & Imputation Method & mean & median & sd & IQR \\ 
  \hline
Cox & MICE.Pmm & 1.025 & 1.013 & 0.975 & 0.825 \\ 
   & MICE.RF & 1.018 & 1.017 & 0.834 & 1.019 \\ 
   & MR & 1.018 & 1.013 & 0.967 & 0.902 \\ 
   & MR.Pmm & 1.030 & 1.027 & 1.003 & 1.065 \\ 
   & mixgb & 1.025 & 1.024 & 1.046 & 1.236 \\ 
   & mixgb.Pmm & 1.021 & 1.013 & 1.066 & 1.361 \\ 
   & naive & 1.017 & 1.018 & 0.959 & 1.011 \\ \hline
  CoxBoost & MICE.Pmm & 1.030 & 1.029 & 0.855 & 0.951 \\ 
 & MICE.RF & 1.023 & 1.022 & 1.055 & 0.909 \\ 
   & MR & 1.018 & 1.006 & 1.032 & 1.242 \\ 
   & MR.Pmm & 1.024 & 1.021 & 0.947 & 1.171 \\ 
   & mixgb & 1.016 & 1.011 & 1.279 & 1.457 \\ 
   & mixgb.Pmm & 1.012 & 1.011 & 0.892 & 0.774 \\ 
   & naive & 1.016 & 1.016 & 1.018 & 0.993 \\ \hline
  Penalised Cox & MICE.Pmm & 1.020 & 1.019 & 0.994 & 1.061 \\ 
   & MICE.RF & 1.015 & 1.010 & 1.257 & 1.234 \\ 
   & MR & 1.012 & 1.010 & 0.909 & 0.796 \\ 
   & MR.Pmm & 1.020 & 1.007 & 0.999 & 0.885 \\ 
   & mixgb & 1.028 & 1.025 & 1.024 & 1.166 \\ 
   & mixgb.Pmm & 1.026 & 1.025 & 1.099 & 1.202 \\ 
   & naive & 1.012 & 1.012 & 1.076 & 1.314 \\ \hline
  Royston-Parmar$\ast$ & MICE.Pmm & 1.033 & 1.026 & 0.860 & 0.834 \\ 
   & MICE.RF & 1.030 & 1.030 & 1.069 & 1.288 \\ 
   & MR & 1.027 & 1.026 & 1.074 & 1.224 \\ 
   & MR.Pmm & 1.020 & 1.008 & 1.028 & 1.258 \\ 
   & mixgb & 1.024 & 1.025 & 0.978 & 1.270 \\ 
   & mixgb.Pmm & 1.009 & 1.009 & 1.038 & 1.114 \\ 
   & naive & 1.009 & 1.011 & 0.988 & 0.718 \\ \hline
  Random Survival Forest & MICE.Pmm & 1.021 & 1.019 & 1.084 & 1.081 \\ 
   & MICE.RF & 1.024 & 1.023 & 0.987 & 1.243 \\ 
   & MR & 1.025 & 1.021 & 0.988 & 0.897 \\ 
   & MR.Pmm & 1.011 & 1.006 & 0.912 & 0.994 \\ 
   & mixgb & 1.016 & 1.012 & 0.955 & 0.926 \\ 
   & mixgb.Pmm & 1.017 & 1.013 & 1.132 & 1.713 \\ 
   & naive & 1.003 & 1.003 & 1.057 & 1.126 \\ 
   \hline
\end{tabular}
\end{table}

\newpage
\noindent\textbf{Brier Score at three Years for the GBSG data}
\begin{figure}[H]
    \centering
    \includegraphics[width = .9\textwidth]{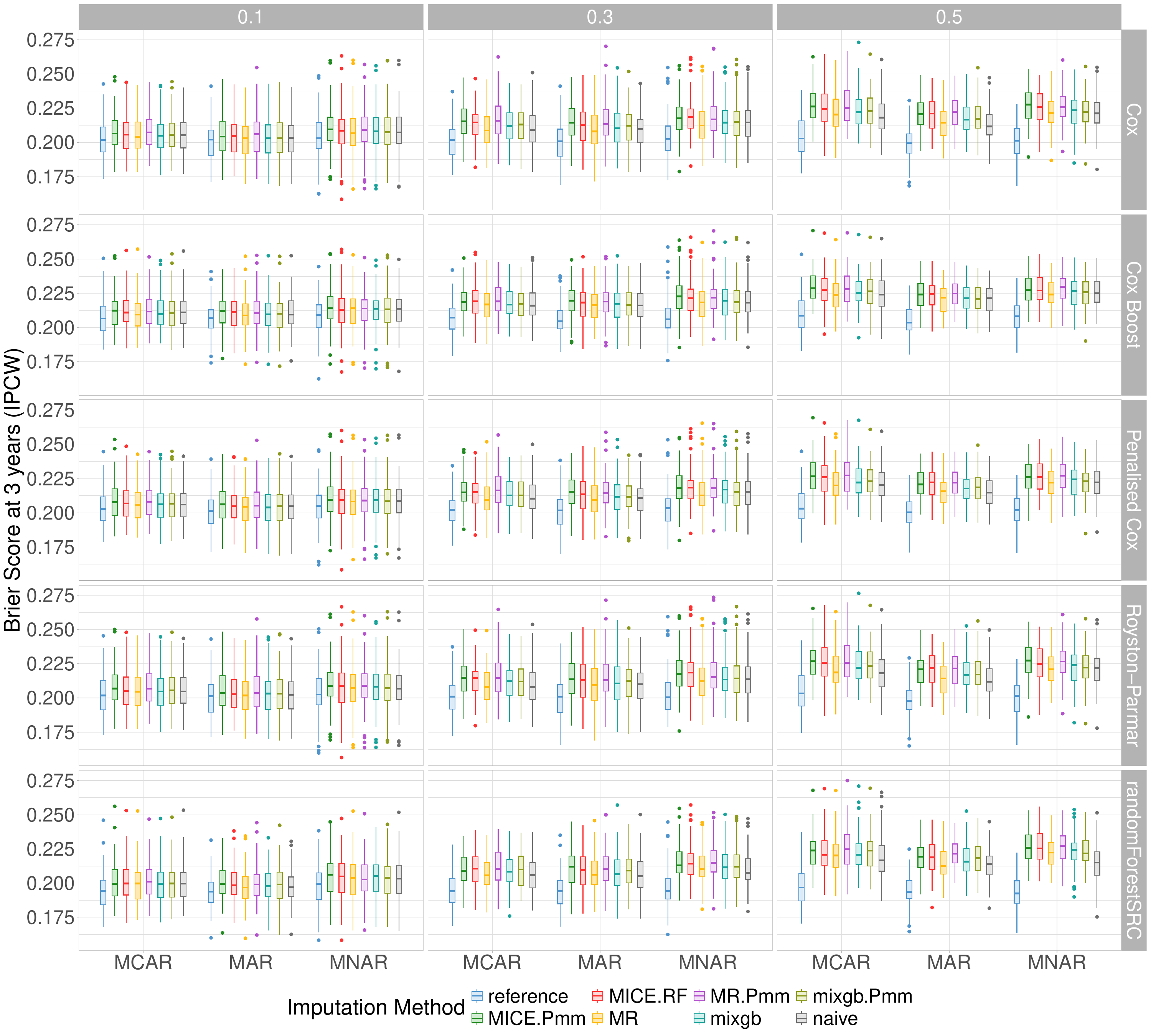}
    \caption{Boxplots of the estimated \textbf{Brier Score at three years} on the test sets for GBSG across different missing rates stratified by imputation and survival models and missing rate.}
    \label{fig:3ysurv_gbsg}
\end{figure}

\begin{table}[H]
\centering
\caption{Summary of Brier Score at three years for GBSG dataset by missingness mechanism. Ratio of the MAR values to the MNAR values. $\ast:$ The models that converged are included.} 
\label{tab:gbsg_3ysurv}
\begin{tabular}{cccccc}
  \hline
Survival Model & Imputation Method & mean & median & sd & IQR \\ 
  \hline
Cox & MICE.Pmm & 0.982 & 0.986 & 0.932 & 0.881 \\ 
   & MICE.RF & 0.988 & 0.991 & 0.945 & 0.997 \\ 
   & MR & 0.984 & 0.985 & 1.063 & 1.068 \\ 
   & MR.Pmm & 0.975 & 0.978 & 0.941 & 1.487 \\ 
   & mixgb & 0.977 & 0.979 & 0.896 & 0.942 \\ 
   & mixgb.Pmm & 0.975 & 0.987 & 0.997 & 1.414 \\ 
   & naive & 0.973 & 0.980 & 0.995 & 1.140 \\ \hline
  CoxBoost & MICE.Pmm & 0.981 & 0.986 & 0.983 & 1.102 \\ 
   & MICE.RF & 0.986 & 0.991 & 1.037 & 1.139 \\ 
  & MR & 0.977 & 0.981 & 0.972 & 1.249 \\ 
   & MR.Pmm & 0.977 & 0.985 & 0.889 & 1.135 \\ 
   & mixgb & 0.980 & 0.983 & 0.956 & 1.171 \\ 
   & mixgb.Pmm & 0.982 & 0.992 & 0.929 & 1.004 \\ 
   & naive & 0.979 & 0.978 & 0.988 & 1.123 \\ \hline
  Penalised Cox & MICE.Pmm & 0.988 & 0.990 & 0.941 & 0.929 \\ 
   & MICE.RF & 0.980 & 0.984 & 0.942 & 1.179 \\ 
   & MR & 0.980 & 0.987 & 0.932 & 1.059 \\ 
   & MR.Pmm & 0.983 & 0.983 & 1.073 & 1.071 \\ 
   & mixgb & 0.972 & 0.976 & 0.950 & 1.392 \\ 
   & mixgb.Pmm & 0.977 & 0.982 & 0.886 & 0.975 \\ 
   & naive & 0.975 & 0.976 & 1.066 & 1.083 \\ \hline
  Royston-Parmar$\ast$ & MICE.Pmm & 0.984 & 0.987 & 1.039 & 0.993 \\ 
   & MICE.RF & 0.970 & 0.973 & 0.921 & 1.479 \\ 
   & MR & 0.975 & 0.978 & 0.881 & 0.897 \\ 
   & MR.Pmm & 0.977 & 0.975 & 1.017 & 1.095 \\ 
   & mixgb & 0.981 & 0.987 & 0.926 & 1.157 \\ 
   & mixgb.Pmm & 0.978 & 0.995 & 0.962 & 1.251 \\ 
   & naive & 0.980 & 0.987 & 0.967 & 1.067 \\ \hline
  Random Survival Forest & MICE.Pmm & 0.986 & 0.990 & 1.064 & 0.945 \\ 
   & MICE.RF & 0.976 & 0.980 & 0.939 & 1.105 \\ 
   & MR & 0.979 & 0.988 & 0.925 & 1.020 \\ 
   & MR.Pmm & 0.983 & 0.982 & 0.916 & 0.890 \\ 
   & mixgb & 0.988 & 0.990 & 1.050 & 1.057 \\ 
   & mixgb.Pmm & 0.976 & 0.978 & 0.981 & 1.362 \\ 
   & naive & 0.982 & 0.988 & 1.004 & 1.256 \\ 
   \hline
\end{tabular}
\end{table}

\newpage
\noindent\textbf{Brier Score for the GBSG data}
\begin{figure}[H]
    \centering
    \includegraphics[width = .9\textwidth]{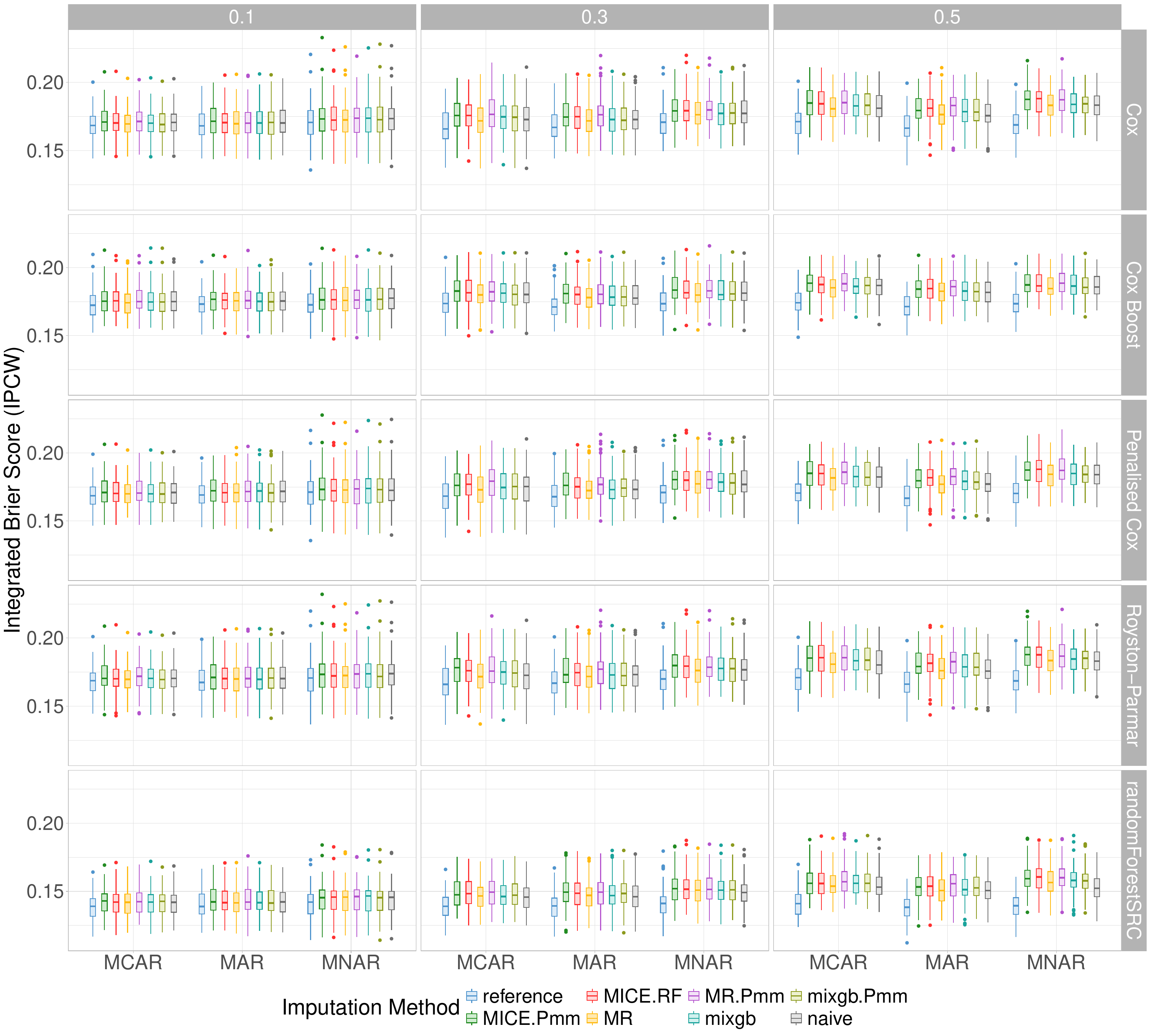}
    \caption{Boxplots of the estimated \textbf{Brier Score} on the test sets for GBSG across different missing rates stratified by imputation and survival models and missing rate.}
    \label{fig:brier_gbsg}
\end{figure}

\newpage
\subsubsection{Results for the Younger Patients}
For the younger patients in the GBSG dataset, the Royston-Parmar model is not displayed here due to convergence issues in 2205 of 7200 models.

\noindent\textbf{C-Index for the younger patients of the GBSG data}
\begin{figure}[H]
    \centering
    \includegraphics[width = .9\textwidth]{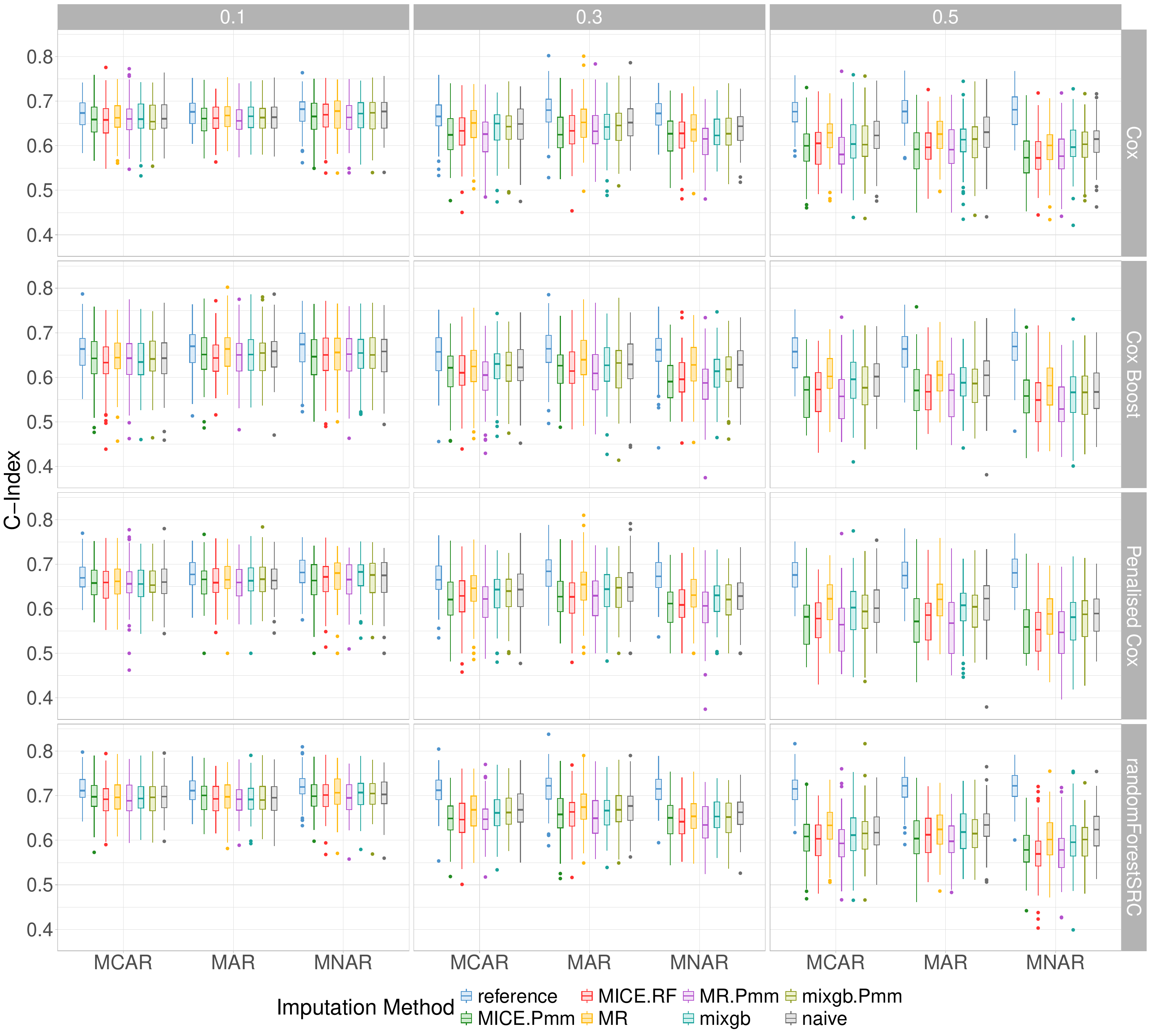}
    \caption{Boxplots of the estimated \textbf{C-Index} on the test sets for patients up to the age of 50 from the GBSG dataset under different missing mechanisms stratified by imputation and survival models and missing rate.}
    \label{fig:c_ind_gbsg_full_young}
\end{figure}

\newpage
\begin{table}[H]
\centering
\caption{Summary of C-Index the younger patients of the GBSG dataset by missingness mechanism. Ratio of the MAR values to the MNAR values. $\ast:$ The models that converged are included.} 
\label{tab:gbsg_cind_younger}
\begin{tabular}{cccccc}
  \hline
Survival Model & Imputation Method & mean & median & sd & IQR \\ 
  \hline
Cox & MICE.Pmm & 1.046 & 1.061 & 1.070 & 0.879 \\ 
   & MICE.RF & 1.019 & 1.023 & 1.168 & 1.529 \\ 
   & MR & 1.041 & 1.028 & 1.125 & 1.067 \\ 
   &MR.Pmm & 1.016 & 1.030 & 1.189 & 1.098 \\ 
   & mixgb & 1.041 & 1.032 & 0.989 & 1.075 \\ 
   & mixgb.Pmm & 1.022 & 1.013 & 1.257 & 1.024 \\ 
   & naive & 1.032 & 1.032 & 1.034 & 1.024 \\ \hline
  CoxBoost & MICE.Pmm & 1.033 & 1.031 & 1.087 & 1.080 \\ 
   & MICE.RF & 1.018 & 1.002 & 1.053 & 0.934 \\ 
   & MR & 1.017 & 1.030 & 1.204 & 0.982 \\ 
   &MR.Pmm & 1.035 & 1.038 & 1.183 & 1.013 \\ 
   & mixgb & 1.008 & 0.995 & 1.004 & 1.073 \\ 
   & mixgb.Pmm & 1.032 & 1.038 & 1.234 & 1.369 \\ 
   & naive & 1.024 & 1.024 & 1.063 & 1.038 \\ \hline
  Penalised Cox & MICE.Pmm & 1.024 & 1.018 & 0.970 & 1.022 \\ 
   & MICE.RF & 1.012 & 0.997 & 1.059 & 1.020 \\ 
   & MR & 1.019 & 1.030 & 1.174 & 1.017 \\ 
   &MR.Pmm & 1.033 & 1.038 & 0.991 & 1.121 \\ 
   & mixgb & 1.042 & 1.034 & 0.845 & 0.992 \\ 
   & mixgb.Pmm & 1.029 & 1.031 & 1.102 & 1.168 \\ 
   & naive & 1.017 & 1.020 & 0.999 & 0.954 \\ \hline
  Royston-Parmar$\ast$ & MICE.Pmm & 1.040 & 1.037 & 1.031 & 1.184 \\ 
   & MICE.RF & 1.024 & 1.009 & 1.029 & 1.081 \\ 
   & MR & 1.025 & 1.012 & 1.158 & 1.134 \\ 
   &MR.Pmm & 1.029 & 1.022 & 1.131 & 1.259 \\ 
   & mixgb & 1.042 & 1.037 & 1.070 & 1.012 \\ 
   & mixgb.Pmm & 1.018 & 1.012 & 1.178 & 1.030 \\ 
   & naive & 1.027 & 1.025 & 1.056 & 0.882 \\ \hline
  Random Survival Forest & MICE.Pmm & 1.027 & 1.021 & 1.154 & 1.204 \\ 
   & MICE.RF & 1.026 & 1.025 & 1.147 & 1.072 \\ 
   & MR & 1.040 & 1.025 & 0.899 & 1.005 \\ 
   &MR.Pmm & 1.036 & 1.043 & 0.996 & 0.989 \\ 
   & mixgb & 1.043 & 1.045 & 1.064 & 1.085 \\ 
   & mixgb.Pmm & 1.020 & 1.034 & 1.034 & 0.949 \\ 
   & naive & 1.021 & 1.021 & 1.061 & 1.088 \\ 
   \hline
\end{tabular}
\end{table}

\newpage
\noindent\textbf{Brier Score at three Years for the younger patients of the GBSG data}
\begin{figure}[h]
    \centering
    \includegraphics[width = .9\textwidth]{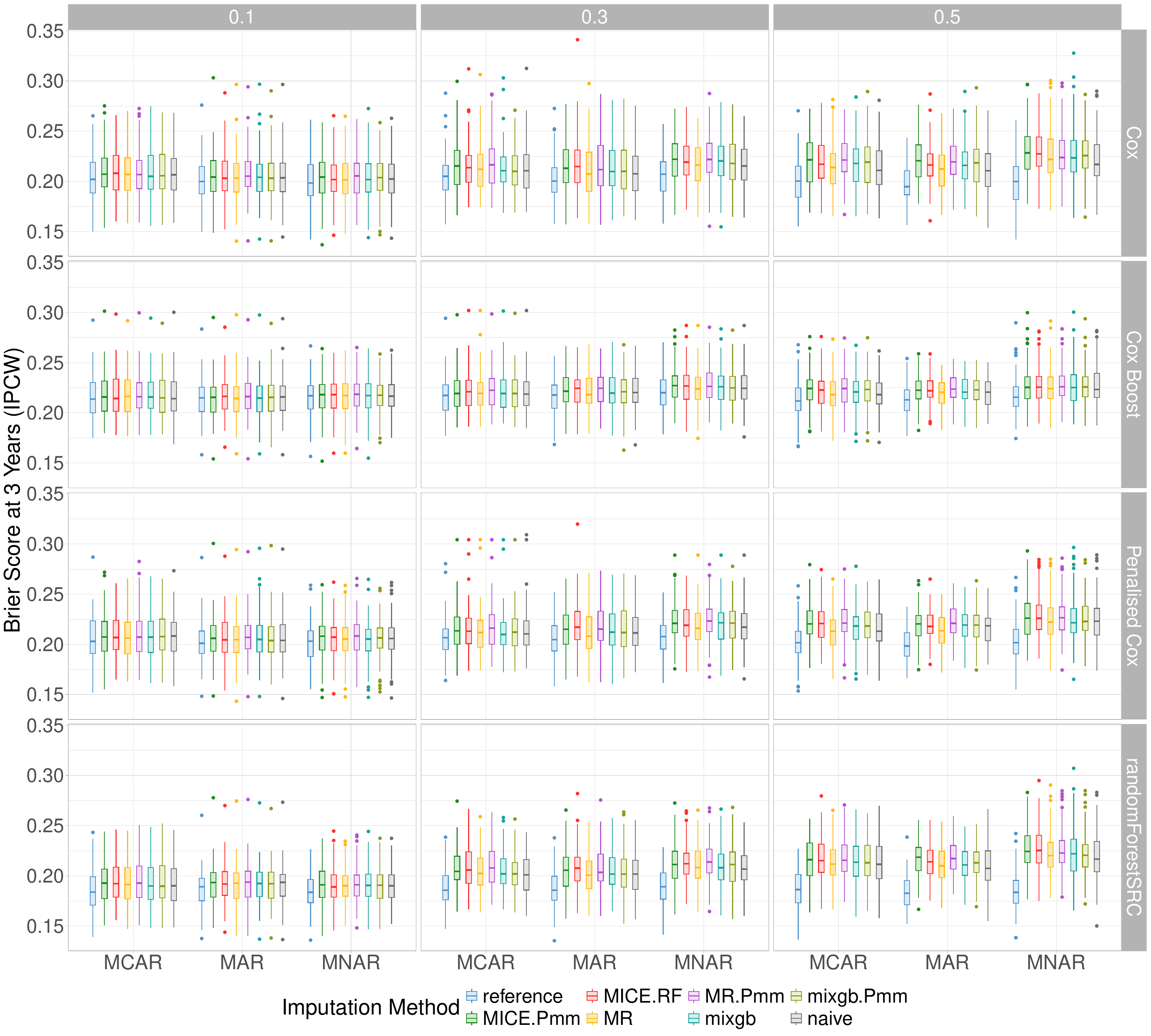}
    \caption{Boxplots of the estimated \textbf{Brier Score at three years} on the test sets for patients up to the age of 50 from the GBSG dataset under different missing mechanisms stratified by imputation and survival models and missing rate.}
    \label{fig:3ysurv_gbsg_full_young}
\end{figure}
\newpage

\begin{table}[H]
\centering
\caption{Summary of Brier Score at three years for the younger patients of the GBSG dataset by missingness mechanism. Ratio of the MAR values to the MNAR values. $\ast:$ The models that converged are included.} 
\label{tab:gbsg_3ysurv_younger}
\begin{tabular}{cccccc}
  \hline
Survival Model & Imputation Method & mean & median & sd & IQR \\ 
  \hline
Cox & MICE.Pmm & 0.972 & 0.975 & 1.019 & 1.138 \\ 
   & MICE.RF & 0.979 & 0.983 & 1.031 & 0.973 \\ 
   & MR & 0.959 & 0.954 & 1.151 & 1.377 \\ 
   &MR.Pmm & 0.991 & 0.991 & 1.261 & 1.062 \\ 
   & mixgb & 0.972 & 0.974 & 1.008 & 1.110 \\ 
   & mixgb.Pmm & 0.964 & 0.955 & 1.122 & 1.175 \\ 
   & naive & 0.959 & 0.963 & 0.999 & 1.012 \\ \hline
  CoxBoost & MICE.Pmm & 0.983 & 0.990 & 1.012 & 0.930 \\ 
   & MICE.RF & 0.980 & 0.982 & 0.944 & 1.019 \\ 
   & MR & 0.968 & 0.953 & 1.140 & 1.193 \\ 
   &MR.Pmm & 0.967 & 0.964 & 1.142 & 1.192 \\ 
   & mixgb & 0.960 & 0.942 & 1.139 & 1.129 \\ 
   & mixgb.Pmm & 0.957 & 0.964 & 1.061 & 0.987 \\ 
   & naive & 0.966 & 0.952 & 1.195 & 1.117 \\ \hline
  Penalised Cox & MICE.Pmm & 0.982 & 0.974 & 1.000 & 1.108 \\ 
   & MICE.RF & 0.968 & 0.960 & 1.093 & 1.020 \\ 
   & MR & 0.970 & 0.964 & 1.112 & 1.094 \\ 
   &MR.Pmm & 0.970 & 0.964 & 1.108 & 1.300 \\ 
   & mixgb & 0.958 & 0.944 & 1.170 & 1.133 \\ 
   & mixgb.Pmm & 0.963 & 0.975 & 1.278 & 1.152 \\ 
   & naive & 0.974 & 0.970 & 1.010 & 1.039 \\ \hline
  Royston-Parmar$\ast$ & MICE.Pmm & 0.979 & 0.992 & 1.020 & 0.991 \\ 
   & MICE.RF & 0.979 & 0.980 & 1.312 & 1.132 \\ 
   & MR & 0.968 & 0.964 & 1.188 & 1.114 \\ 
   &MR.Pmm & 0.976 & 0.958 & 1.050 & 1.190 \\ 
   & mixgb & 0.950 & 0.958 & 1.170 & 1.226 \\ 
   & mixgb.Pmm & 0.974 & 0.973 & 1.050 & 1.072 \\ 
   & naive & 0.968 & 0.955 & 1.090 & 0.946 \\ \hline
  Random Survival Forest & MICE.Pmm & 0.981 & 0.973 & 0.974 & 1.083 \\ 
   & MICE.RF & 0.969 & 0.959 & 1.208 & 1.192 \\ 
   & MR & 0.964 & 0.973 & 1.047 & 1.303 \\ 
   &MR.Pmm & 0.972 & 0.958 & 1.075 & 1.330 \\ 
   & mixgb & 0.958 & 0.952 & 1.174 & 1.096 \\ 
   & mixgb.Pmm & 0.972 & 0.979 & 1.129 & 1.129 \\ 
   & naive & 0.966 & 0.975 & 1.046 & 1.198 \\ 
   \hline
\end{tabular}
\end{table}

\newpage
\noindent\textbf{Brier Score for the younger patients of the GBSG data}
\begin{figure}[h]
    \centering
    \includegraphics[width = .9\textwidth]{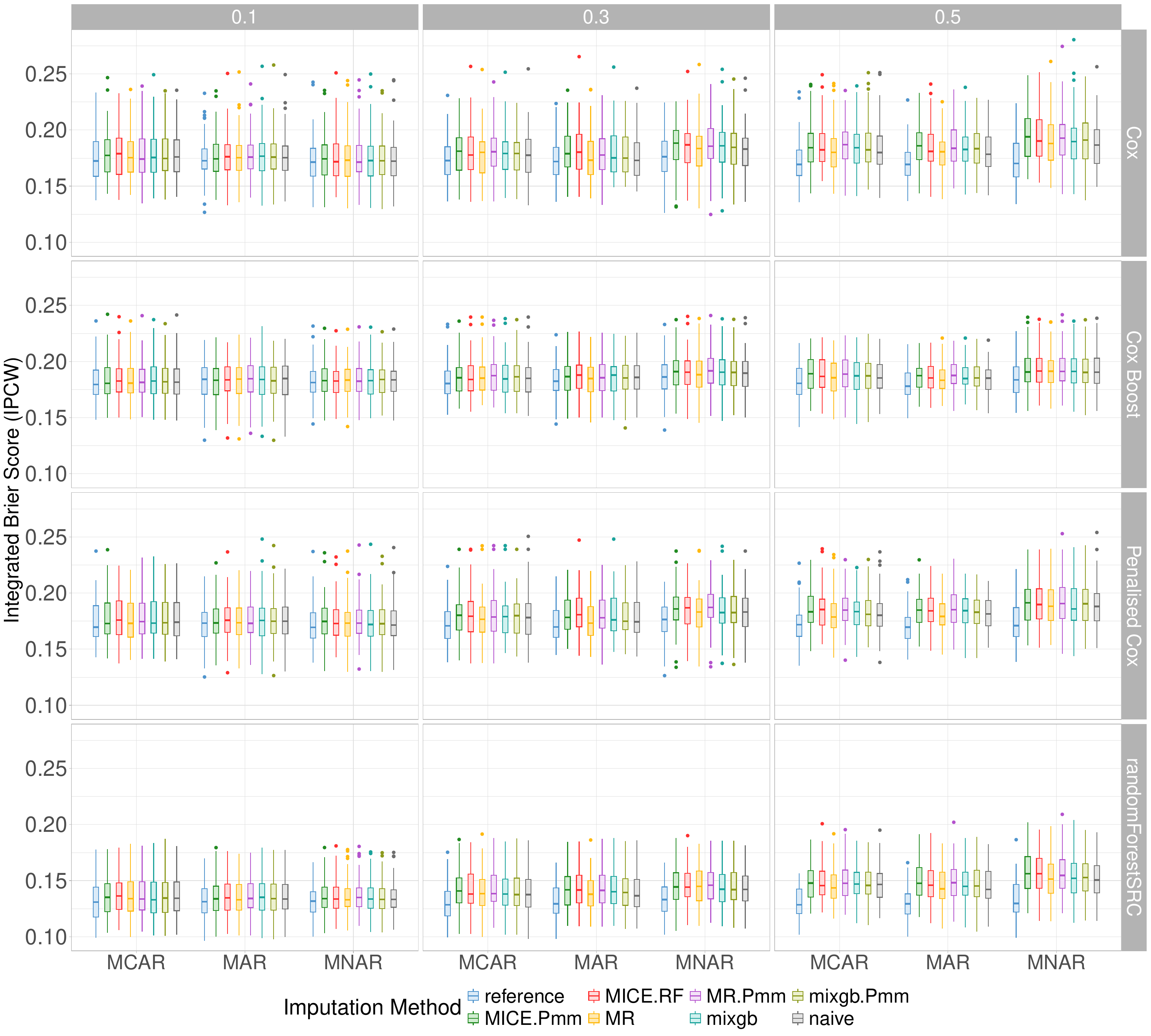}
    \caption{Boxplots of the estimated \textbf{Brier Score} on the test sets for patients up to the age of 50 from the GBSG dataset under different missing mechanisms stratified by imputation and survival models and missing rate.}
    \label{fig:brier_gbsg_full_young}
\end{figure}

\end{document}